\documentclass[aps,pre,reprint,superscriptaddress,citesort,nolongbibliography, floatfix]{revtex4-2}

\usepackage{graphicx}
\usepackage{amsmath}
\usepackage{amsfonts}
\usepackage{booktabs}
\usepackage{bm}
\usepackage{hyperref}
\usepackage{xcolor}
\usepackage{gensymb}
\definecolor{tab_blue}{HTML}{1F77B4}
\hypersetup{ breaklinks=true, colorlinks=true, linkcolor=tab_blue, filecolor=tab_blue, urlcolor=tab_blue,
 citecolor=tab_blue,
}

\usepackage{array}

\makeatletter
\providecommand\dataavailabilityname{Data Availability}
\newenvironment{dataavailability}{%
 \acknowledgments@sw{%
  \expandafter\section\expandafter*\expandafter{\dataavailabilityname}%
 }{%
  \par
  \phantomsection
  \addcontentsline{toc}{section}{\protect\numberline{}\dataavailabilityname}%
 }%
}{%
 \par
}%
\makeatother

\begin{document}

\title{A Fully Differentiable Lattice Boltzmann Method for Data-Driven Kinetic Modelling of Collisionless Plasmas}

\author{Johannes Martin}
\affiliation{Fluids and Flows group and J. M. Burgers Center for Fluid Mechanics, Department of Applied Physics and Science Education, Eindhoven University of Technology, 5600 MB Eindhoven, Netherlands}

\author{Alessandro Gabbana}
\affiliation{University of Ferrara and INFN Ferrara - 44122 Ferrara, Italy}

\author{Gianluca Di Staso}
\affiliation{Fluids and Flows group and J. M. Burgers Center for Fluid Mechanics, Department of Applied Physics and Science Education, Eindhoven University of Technology, 5600 MB Eindhoven, Netherlands}
\affiliation{FLOW Matters Consultancy B.V., Groene Loper 5, 5612AE Eindhoven, The Netherlands}

\author{Alessandro Corbetta}
\affiliation{Fluids and Flows group and J. M. Burgers Center for Fluid Mechanics, Department of Applied Physics and Science Education, Eindhoven University of Technology, 5600 MB Eindhoven, Netherlands}

\author{Federico Toschi}
\affiliation{Fluids and Flows group and J. M. Burgers Center for Fluid Mechanics, Department of Applied Physics and Science Education, Eindhoven University of Technology, 5600 MB Eindhoven, Netherlands}

\author{Herman J.H. Clercx}
\affiliation{Fluids and Flows group and J. M. Burgers Center for Fluid Mechanics, Department of Applied Physics and Science Education, Eindhoven University of Technology, 5600 MB Eindhoven, Netherlands}

\begin{abstract}
Collisionless plasmas exhibit kinetic phenomena that are challenging to capture with reduced
numerical models. Particle-in-cell (PIC) methods provide a direct kinetic description, but their
computational cost and statistical noise motivate the search for alternative approaches.
In this work, we show that the lattice Boltzmann method (LBM), traditionally designed to recover
hydrodynamic behaviour through a discrete-velocity formulation, can describe collisionless plasma
dynamics when its collision operator is learned from data. The limited discrete-velocity
representation of LBM cannot resolve the fine phase-space structures generated by Landau damping,
which eventually leads to spurious numerical recurrence. We address this limitation by embedding the
unresolved kinetic dynamics in a multiple-relaxation-time (MRT) collision operator, whose relaxation
rates are learned from high-fidelity PIC simulations through a fully differentiable LBM solver. For
Landau damping of Langmuir waves, the learned model recovers the kinetic dispersion relation, in
both damping rate and oscillation frequency. The learned rates generalize to unseen wavenumbers and,
after rescaling, transfer to different numerical resolutions. At equal time to solution, the error
of the resulting solver is more than an order of magnitude smaller than that of PIC, and the solver
follows the damped dynamics well below the PIC noise floor. These results position data-driven LBM
as a promising approach to reduced kinetic modelling of collisionless plasmas.
\end{abstract}
 
\maketitle  
 
%%==================================================================================================
\section{Introduction}
%%==================================================================================================
%
Many plasmas of fundamental and practical interest operate in regimes where a kinetic description is
essential. When the particle collision time $\tau_{\text{c}}$ becomes comparable to or longer than
the characteristic dynamical time $\tau_{\text{d}}$, collisions are no longer frequent enough to
maintain local thermodynamic equilibrium, and the velocity distribution can deviate significantly
from the Maxwellian form. This limits the validity of fluid models, which evolve only a few
macroscopic moments such as density, momentum, and energy~\cite{boltzman-book, plasma_book}.
Collisionless plasmas represent the extreme of this regime, in which the particle dynamics are
governed by collective, self-consistent electromagnetic fields and must be described through the
full particle distribution function. They provide a prototypical setting for purely kinetic
phenomena, such as Landau damping and phase-space filamentation, and raise the long-standing
question of how much of this dynamics can be captured by reduced descriptions with fewer degrees of
freedom. Besides its fundamental interest, an efficient description of these regimes is essential
for a wide range of technological applications involving weakly collisional plasmas, ranging from
particle accelerators~\cite{particle-accelerator-1, particle-accelerator-2} and electric thrusters~\cite{thruster-1, thruster-2} up to
spacecraft re-entry~\cite{space_craft_1, space_craft_2} and nuclear fusion~\cite{fussion, inertial-confinement-fusion}.

For a collisionless ($\tau_{\text{c}} \to \infty$), unmagnetized ($\vec{B} = 0$) plasma, the
dynamics are governed by the coupled Vlasov-Poisson equations~\cite{Vlasov}, which describe the
evolution of a charged species under the influence of its self-consistent electric field (see
Sec.~\ref{sec:theory}). Direct numerical simulations of these equations on an Eulerian phase-space
grid are possible~\cite{fussion, thruster-1}, but quickly become very expensive, owing to the high
dimensionality of phase space. Particle-based methods, most notably the particle-in-cell (PIC)
method~\cite{PIC1, PIC2}, remain the most widely used approach for kinetic plasma
simulations~\cite{most-used, noise, review_methods}, since they offer a favourable balance between
physical fidelity and computational cost. Instead of discretizing phase space, PIC samples it with a
finite set of Lagrangian computational particles, each representing a localized region of phase
space that contains many physical particles. The price to pay is statistical noise, which decreases
only as the inverse square root of the number of computational particles~\cite{scaling_ppc}, so that
accurate results require a large number of particles per cell. Fluid models~\cite{plasma_book}, on
the contrary, evolve a finite set of moments of the distribution function; they are free of noise
and far cheaper, but discard the kinetic information that PIC retains. A description that retains
kinetic physics at a cost and noise level closer to those of fluid models is therefore highly
desirable.

The need for such a description is most pressing in multiscale problems, where treating every
species kinetically is computationally infeasible. A prominent example is the separation of scales
between electrons and ions. Being much lighter than ions, electrons evolve on substantially shorter
timescales, so that resolving their dynamics kinetically alongside the comparatively slow ion
dynamics is prohibitively expensive. Hybrid-PIC methods (see e.g.~\cite{hybrid-1, hybrid-2} for
recent implementations) therefore treat only the ions as kinetic PIC particles, while modelling the
electrons as a fluid. The accuracy of the electron fluid model depends on the number of moments
retained, as well as on the closure chosen to truncate the infinite hierarchy of moment equations.
The simplest and most widely used approach assumes a Maxwellian electron distribution, thereby
neglecting all kinetic effects. More advanced closures can partially recover these effects; a
notable example is the Hammett-Perkins closure~\cite{Hammet_Perkins}, which reproduces Landau
damping. However, such closures are derived for specific regimes, are typically non-local, and do
not easily carry over to general-purpose PIC codes. This calls for a reduced electron model that
retains kinetic fidelity without relying on an explicit closure, while remaining cheap, local, and
parallel enough to be embedded in a PIC code.

The lattice Boltzmann method (LBM)~\cite{LBM_BOOK_1, LBM_BOOK_2} occupies a middle ground between
fluid and kinetic descriptions, which makes it a natural candidate for such a reduced model. In the
last decades, LBM has gained popularity in fluid dynamics as an accurate and efficient alternative
to conventional Navier-Stokes solvers, and it has since been extended to a wide variety of physical
systems~\cite{LBM_quantum, relativistic_lbm_review, lbm_soft_glass}. At variance with conventional
fluid solvers, LBM takes root in kinetic theory and evolves particle distribution functions
obeying a discretized Boltzmann equation, thus retaining information on the velocity distribution
beyond the lower-order moments. This kinetic representation is, however, restricted to a small set
of discrete velocities, which replaces the continuous velocity space of the underlying kinetic
theory. Precisely because of this restriction, the method inherits several practical advantages of
fluid solvers, being grid-based, free of statistical noise, and well suited to parallel computing.
Several authors have applied LBM to plasma dynamics~\cite{plasma_isothermal_lbm, benzi_plasma_pre,
plasma_wakefield_lbm}, focusing primarily on the fluid (i.e. highly collisional) regime. Direct
modelling of the collisionless Vlasov-Poisson system has received far less attention, and for a
fundamental reason. Collisions are at the heart of LBM, whose stream-and-collide algorithm relies on
the collision step to relax the populations towards local equilibrium, a process that is absent in
collisionless plasmas. Even the closest precedent, the work of Macnab et al.~\cite{lbm-non-local},
remains in the fluid regime, since it evolves only the continuity equation on a three-velocity
lattice and obtains Landau damping entirely from the Hammett-Perkins closure, whose non-locality
severely limits the computational advantage of LBM.

The central difficulty is that a discrete velocity set can resolve phase-space structures only down
to a finite scale. For kinetic phenomena such as Landau damping, which continuously transfer
information towards ever finer velocity scales, even a large velocity set reproduces the correct
behaviour only up to a finite time, after which the solution is corrupted by numerical
recurrence~\cite{recurence_1, recurence_2}, a spurious revival of the initial perturbation.
Enlarging the velocity set merely postpones it.

Rather than resolving these structures, the central idea of this work is to embed their effect in
the dynamics of the moments that the velocity set does retain, in the same spirit in which subgrid
models~\cite{smagorinsky} and hyperviscosity~\cite{hyperviscosity} represent unresolved scales in
simulations of turbulence. In LBM, the natural place for this embedding is precisely the step that
the collisionless limit leaves empty, namely the local collision operator. The collisions introduced
in this way are artificial, since they do not model Coulomb collisions but act as a regularization,
an established remedy for recurrence in Hermite-based Vlasov solvers~\cite{artificial_collisions,
fourier-hermite-recurence}. While the single-relaxation-time BGK operator~\cite{BGK} relaxes all
moments at a common rate, the multiple-relaxation-time (MRT) operator~\cite{mrt} assigns independent
rates to different moments. This additional freedom is what makes the embedding possible, but it
also raises the question of how the rates should be chosen.

Since the rates bear no closed-form relation to the missing kinetic physics, and their number grows
with the size of the velocity set, we determine them from data. In plasma physics, data-driven
modelling has so far been explored mainly for fluid closures, learned either from known analytic
closures~\cite{ML_plasma_1, ML_plasma_2} or directly from kinetic
simulations~\cite{ML_plasma_kinetic_1, ML_plasma_kinetic_2, ML_plasma_discovery_1,
ML_plasma_discovery_2} (see~\cite{ML_plasma_review} for a review). Within LBM, on the other hand,
collision operators have been learned directly at the kinetic level~\cite{learn-collision-operator},
also with the aim of improving under-resolved simulations~\cite{subgrid-modelling,
learning-collision-operator-invariant}. A key enabler is a differentiable solver~\cite{diff_lbm_1,
diff_lbm_2}, in which the gradient of a loss defined on the simulation output with respect to the
model parameters is obtained by backpropagating through the full time integration, so that the
parameters are trained in the same dynamical setting in which they are later used.

In this work, we develop a fully differentiable lattice Boltzmann solver for the collisionless
Vlasov-Poisson system, hereby dubbed VP-LBM, in which the kinetic physics lost to the finite
velocity set is embedded in MRT relaxation rates learned from PIC simulations. At variance with
closure-based approaches, the scheme retains a genuinely kinetic description, and the collision step
remains local. We use PIC as a reference since the method is ultimately intended for bounded,
geometrically complex domains, in which PIC is the method of choice. The rates are learned at two
levels. First, we optimize them directly for a single plasma regime, which establishes what the
embedding can achieve and allows a direct comparison with a BGK operator fitted to the same data.
Second, we train a small neural network that maps the dimensionless wavenumber $k\lambda_D$ to the
rates, providing a model that also predicts the rates for regimes not seen during training.

As a proof of concept, we consider Langmuir waves and their Landau damping, the canonical benchmark
separating fluid from kinetic behaviour, for which exact references are available from linear
kinetic theory. Our main results are as follows: i) with optimized MRT rates, VP-LBM suppresses
recurrence and recovers the correct damping rate and oscillation frequency, whereas a BGK operator
suppresses recurrence only at the cost of an incorrect damping rate; ii) the learned rates transfer
to other numerical resolutions without retraining; iii) with network-predicted rates, stencils from
D2Q25 onwards reproduce the kinetic dispersion relation over the full range of wavenumbers
considered; iv) at equal time to solution, the error of VP-LBM is more than an order of magnitude
smaller than that of PIC, and VP-LBM follows the damped dynamics well below the PIC noise floor.
Throughout this work we restrict ourselves to the linear regime, and discuss the extension to
nonlinear dynamics in Sec.~\ref{sec:conclusion}.

This paper is organized as follows. In Sec.~\ref{sec:theory} we review the theoretical background.
In Sec.~\ref{sec:method} we introduce the collisionless lattice Boltzmann scheme for the
Vlasov-Poisson system, its extension with an MRT collision operator, and the differentiable
procedure used to learn the relaxation rates. In Sec.~\ref{sec:results} we present the numerical
results, and concluding remarks and future directions are summarized in Sec.~\ref{sec:conclusion}.
The PIC and standard LBM methods are briefly reviewed in Appendices~\ref{app:pic} and~\ref{app:lbm},
the construction of the MRT moment basis is given in Appendix~\ref{app:mrt-d2q9}, and additional
results are collected in Appendix~\ref{app:add-res}.

%%==================================================================================================
\section{Theoretical background}\label{sec:theory}
%%==================================================================================================

In this work, we consider a collisionless, unmagnetized plasma, in which each species $s$ evolves
under the influence of the self-consistent electric field according to the Vlasov-Poisson
equations~\cite{Vlasov},

\begin{equation}\label{eq:vlasov}
\partial_t f_s + \vec{v}\cdot\nabla_{\vec{x}} f_s - \frac{q_s}{m_s}\,\nabla_{\vec{x}} V
\cdot\nabla_{\vec{v}} f_s = 0, 
\end{equation}
\begin{equation}\label{eq:poisson}
  \nabla_{\vec{x}}^2 V = -\frac{1}{\varepsilon_0} \sum_s q_s \int f_s\, d\vec{v}, 
\end{equation}
with $f_s = f_s(\vec{x}, \vec{v}, t)$ the single-particle distribution function of species $s$,
$q_s$ and $m_s$ its charge and mass, $\vec{x}$, $\vec{v}$ and $t$ the position, velocity and time
coordinates, $V=V(\vec{x},t)$ the electrostatic potential, and $\varepsilon_0$ the vacuum
permittivity. Two characteristic scales govern the dynamics of the system, namely the plasma
frequency $\omega_p$ and the Debye length $\lambda_D$, defined as

\begin{align}
    \omega_p &= \sqrt{\frac{n_sq_s^2}{m_s\varepsilon_{0}}}, \label{eq:plasma-freq}\\
    \lambda_D &= \sqrt{\frac{\varepsilon_0 k_B T_s}{n_s q_s^2}} \label{eq:debye},
\end{align}
with $n_s$ and $T_s$ the number density and temperature of species $s$, and $k_B$ the Boltzmann
constant. In this work, we focus on the electron dynamics, and treat the ions as a stationary
neutralizing background; in what follows we therefore drop the species index from the distribution
function. The electron plasma frequency is the natural frequency at which the electrons oscillate in
response to a charge perturbation in the cold limit, i.e. neglecting their thermal motion, and
$\omega_p^{-1}$ sets the fastest timescale of the system. The Debye length is the distance over
which the surrounding plasma screens the field of an individual charge, and sets the smallest
relevant spatial scale.

The two benchmarks considered in this work, Langmuir waves and Landau damping, follow from a linear
perturbation analysis~\cite{plasma_book} of Eqs.~\eqref{eq:vlasov} and~\eqref{eq:poisson}, obtained
by writing the distribution function as $f(\vec{x}, \vec{v}, t) = f_0(\vec{v}) + f_1(\vec{x},
\vec{v}, t)$, with $f_1$ a small perturbation of the homogeneous equilibrium $f_0$. The linearized
system admits plane-wave solutions, the Langmuir waves, in which the perturbed distribution function
and the electric field oscillate coherently,

\begin{equation}
    \begin{aligned}
        f_1(\vec{x},\vec{v},t) &\propto\,e^{i(\vec{k}\cdot\vec{x}-\omega t)}, \\
        E_1(\vec{x},t) &\propto \,e^{i(\vec{k}\cdot\vec{x}-\omega t)},
    \end{aligned}
    \label{eq:planewave}
\end{equation}
with a common wavevector $\vec{k}$ and frequency $\omega$. Since Langmuir waves are longitudinal, we
can take the wavevector along the $x$-axis without loss of generality, and the dispersion relation
reads

\begin{equation}
    1 = \frac{\omega_p^2}{k^2}
    \int_{-\infty}^{+\infty}
    \frac{\partial \hat{f}_0(v)/\partial v}{\,v - (\omega/k)\,}\,\mathrm{d}v ,
    \label{eq:dispersion}
\end{equation}
where $v$ now denotes the velocity component along $x$, and $\hat{f}_0(v)$ the normalized
one-dimensional equilibrium distribution, which in what follows we take to be Maxwellian.

In the long-wavelength limit $k\lambda_D \ll 1$, the pole at the phase velocity $\omega/k$ lies far
in the tail of the equilibrium distribution, so that its contribution is exponentially small.
Expanding the dispersion relation in $kv/\omega$ then yields the Bohm-Gross
relation~\cite{Bohm-Gross},

\begin{equation}
    \omega^2 = \omega_p^2 (1 + 3 \lambda_D^2k^2).
    \label{eq:bohm-gross}
\end{equation}

Although the Bohm-Gross relation was originally derived from a kinetic description, it can also be
obtained from the fluid equations (continuity and momentum), closed by a one-dimensional adiabatic
equation of state with adiabatic index $C_p/C_V = 3$~\cite{plasma_book}. Undamped Langmuir waves are
thus not an inherently kinetic phenomenon, and can be modelled with purely fluid approaches.

As $k\lambda_D$ increases, typically for $k\lambda_D \gtrsim 0.25$, the phase velocity $\omega/k$
approaches the thermal bulk of the equilibrium distribution, and the contribution of the pole can no
longer be neglected. Landau showed~\cite{landau_damping} that the proper treatment of the resonance,
obtained by analytically continuing the integral in Eq.~\eqref{eq:dispersion} to complex
frequencies, yields $\omega = \omega_r - i \gamma$. If the equilibrium distribution decreases with
$|v|$ at the phase velocity, as is the case for a Maxwellian, $\gamma$ is positive, i.e. the wave is
damped through the resonant interaction with particles travelling close to its phase velocity, and
its real frequency $\omega_r$ departs from the Bohm-Gross prediction. This effect, known as Landau
damping, is purely kinetic in nature, and cannot be captured by fluid models without ad hoc
closures. For a Maxwellian, the roots of Eq.~\eqref{eq:dispersion} have no closed form and must be
computed numerically; in this work, we take the values computed by Canosa~\cite{dispersion_true} as
reference for both $\omega_r$ and $\gamma$.

%%==================================================================================================
\section{Methodology}\label{sec:method}
%%==================================================================================================
%
%%==================================================================================================
\subsection{Lattice Boltzmann method for the Vlasov-Poisson system}
%%==================================================================================================
%
In LBM, the distribution function is represented at each lattice node by a set of $q$ populations
$f_i(\vec{x},t)$, one per discrete velocity $\vec{c}_i$, which we collect into the vector $\bm{f} =
(f_0, \ldots, f_{q-1})^\top$. Throughout this work, arrows denote vectors in $\mathbb{R}^d$, with
$d$ the number of spatial dimensions, whereas bold symbols denote algebraic vectors of any other
dimension. An overview of the standard LBM algorithm is provided in Appendix~\ref{app:lbm}; here, we
describe the modifications required to model the Vlasov-Poisson system.

In the absence of collisions, and in the presence of a body force with acceleration $\vec{a} =
-(q_s/m_s)\nabla_{\vec{x}} V$, the Boltzmann equation reduces to the Vlasov equation,
Eq.~\eqref{eq:vlasov}. Accordingly, only two modifications of the standard LBM scheme are required:
i) the collision step is omitted, which corresponds to taking the relaxation time $\tau \to \infty$,
so that the populations free-stream along the characteristics; ii) the self-consistent electric
force is added at every time step. To include the force, we employ the exact difference
method~\cite{EDM}, in which the forcing term is given by the change in the equilibrium distribution
due to the velocity increment over one time step,

\begin{equation}
    F_i = f_i^{\rm eq}(\rho, \vec{u} + \vec{a} \Delta t) - f_i^{\rm eq}(\rho, \vec{u}),
    \label{eq:edm}
\end{equation}
with $\rho$ and $\vec{u}$ the local density and velocity, and $f_i^{\rm eq}$ the discrete
equilibrium distribution, Eq.~\eqref{eq:lbm-equilibrium}. At variance with other common LBM forcing
schemes, such as Guo forcing~\cite{Guo}, the exact difference method does not depend on the
relaxation time, and therefore applies unchanged both to the collisionless scheme and to the MRT
scheme introduced in Sec.~\ref{sec:collisional_reg}.
%
% \ag{Place somewhere a schematic of the algorithm?}
%

The electric field is obtained by solving the Poisson equation, Eq.~\eqref{eq:poisson}, for which
any suitable numerical method can be used. Since the PIC code used as a reference employs a spectral
Poisson solver based on fast Fourier transforms, we adopt the same approach for the LBM simulations,
so as to ensure a fair comparison between the two methods. Besides, charge neutrality is then
enforced directly by setting to zero the $k=0$ mode of the Fourier-transformed Poisson equation,
which implicitly assumes a stationary neutralizing ion background. We remark that the spectral
solver is a non-local operation, since each field solve requires information from the entire domain;
this non-locality is, however, a feature of the chosen reference solver, and not of the LBM scheme
itself.

The lattice Boltzmann method is naturally formulated in lattice units, in which the grid spacing and
the time step are set to unity, $\Delta x = \Delta t = 1$, and velocities are measured in units of
$\Delta x / \Delta t$. In addition, we set $q_s = m_s = 1$ and a unit background density, $\rho =
1$, so that the coupling strength between charge and acceleration is controlled through the vacuum
permittivity alone, with $\omega_p = \varepsilon_0^{-1/2}$. Accurate simulations require both the
inverse plasma frequency and the Debye length to be well resolved, i.e. $\omega_p^{-1} \gg \Delta t$
and $\lambda_D \gg \Delta x$, in direct analogy with the resolution constraints of PIC
(Appendix~\ref{app:pic}). In LBM, however, these two scales are not independent. Each velocity
stencil is constructed from a Gauss-Hermite quadrature around a reference temperature $T_r$, which
defines the lattice speed of sound

\begin{equation}
    c_s = \sqrt{\frac{k_B T_{r}}{m_s}}.
    \label{eq:speed_of_sound}
\end{equation}

The speed of sound is therefore not a free thermodynamic variable, but a fixed numerical parameter
of the chosen stencil (see Tab.~\ref{tab:lbm_parameters} in Appendix~\ref{app:lbm}). Since the equilibrium,
Eq.~\eqref{eq:lbm-equilibrium}, is isothermal at the reference temperature, the plasma temperature
is locked to it, $T_s = T_r$, and combining Eqs.~\eqref{eq:plasma-freq} and~\eqref{eq:debye} yields

\begin{equation}\label{eq:cs-constraint}
    \lambda_D = \frac{c_s}{\omega_p},
\end{equation}
which links the numerical and the physical scales. For a given stencil, the choice of
$\varepsilon_0$ thus fixes both $\omega_p$ and $\lambda_D$ in lattice units.

\subsection{Learned multiple-relaxation-time collisions}
\label{sec:collisional_reg}

\begin{figure*}[t]
    \centering
    \includegraphics{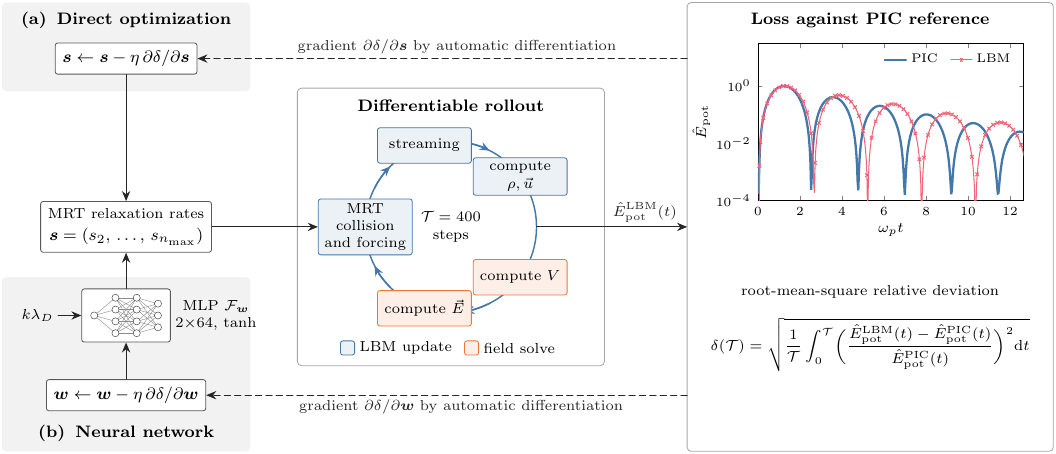}
    \caption{Schematic representation of the two approaches employed for the optimization of the MRT relaxation rates $\bm{s}$. For a given set of relaxation rates, a full rollout simulation over a fixed horizon of $\mathcal{T}=400$ time steps is performed, yielding the time evolution of the (normalized) electric potential energy $\hat{E}_{\rm pot}^{\rm LBM}(t)$. Within the rollout cycle, blue boxes denote the steps of the LBM update, while orange boxes denote the electrostatic field solve, which couples the scheme to the Poisson equation. The resulting energy profile (red crosses) is compared with a reference PIC simulation (solid blue line), and the loss is defined as the root-mean-square relative deviation $\delta$. Solid arrows indicate the forward pass, and dashed arrows the gradients of the loss, obtained via automatic differentiation. In (a), since the LBM solver is fully differentiable, the gradient $\partial \delta/\partial \bm{s}$ is directly available, and the relaxation rates are optimized via gradient descent with learning rate $\eta$. In (b), a multilayer perceptron (MLP) with two hidden layers of 64 neurons and $\tanh$ activations is employed to learn a functional mapping from the physical parameter $k\lambda_D$ to the relaxation rates, $\bm{s} = \mathcal{F}_{\bm{w}}(k \lambda_D)$; in this case, gradient descent is performed on the network parameters $\bm{w}$ rather than directly on $\bm{s}$.}
    \label{fig:differ-lbm}
\end{figure*}

For Landau damping, the finite velocity set of LBM leads to the numerical recurrence discussed above.
As the Langmuir wave damps, the perturbation develops filaments on ever finer
velocity scales. On a uniform velocity grid with spacing $\Delta v$, these are eventually aliased,
and the initial state recurs after $T_{\mathrm{rec}} = 2\pi/(k\Delta v)$~\cite{recurence_2,
fourier-hermite-recurence}. LBM stencils, however, are Gauss-Hermite quadratures rather than uniform
grids, and a more natural picture is provided by the Hermite expansion of the distribution function,
on which LBM is built. In this basis, filamentation is a cascade towards Hermite modes of
increasingly higher order, and the highest mode retained by the truncated expansion acts as a
reflecting boundary, which sends the perturbation back towards the lower modes and causes a spurious
revival of the electric field energy~\cite{fourier-hermite-recurence, reccurence_hermite}.

To address this, we employ a multiple-relaxation-time (MRT) collision operator~\cite{mrt}, which
embeds the effect of the truncated Hermite moments in the dynamics of the moments retained by the
stencil. Artificial collisions damp the highest Hermite modes, and thereby suppress the reflection
at the truncation boundary~\cite{fourier-hermite-recurence}. In Hermite-based Vlasov solvers, the
usual choices are the Lenard-Bernstein operator~\cite{Lenard-Bernstein} and its hypercollisional
generalizations~\cite{reccurence_hermite}. Projected onto the Hermite basis, both act diagonally,
with each coefficient relaxing independently. In terms of the LBM relaxation time $\tau_n$ of the
moments of degree $n$, both take the form $\tau_n = (n_{\max}/n)^p\, (\tau_{n_{\max}} - 1/2) + 1/2$,
with $p = 1$ for Lenard-Bernstein and $p > 1$ for hypercollisions~\cite{artificial_collisions},
while $p=0$ recovers BGK. The MRT operator has the same diagonal structure in moment space, albeit
in a polynomial basis that, in the weighted construction employed in most of this work (Appendix~\ref{app:mrt-d2q9}), is orthonormal under the same weighted inner product as the Hermite basis; besides, it is routinely employed as a
regularization mechanism in conventional LBM~\cite{lbm_reg_1, lbm_reg_2, lbm_reg_3}. However, while
Lenard-Bernstein and hypercollisional operators prescribe the shape of the profile $\tau_n$, leaving
only $\tau_{n_{\max}}$ (and $p$) as free parameters, MRT assigns an independent relaxation time to
every non-conserved moment degree. We expect this additional freedom to be essential for LBM, since
with the small velocity sets employed here the discretization loses more of the kinetic physics than
a one- or two-parameter profile can compensate for. Furthermore, Pezzi et
al.~\cite{fourier-hermite-recurence} showed that no single collision frequency recovers the correct
Landau damping over a range of wavenumbers, since more strongly damped modes require stronger
collisions; this motivates the wavenumber-dependent rates learned in Sec.~\ref{sec:diff-lbm}. A
comparison between the learned MRT rates and the Lenard-Bernstein and hypercollisional operators is
presented in Appendix~\ref{app:add-res}.

The MRT operator is best defined in moment space, in which the moments of the populations are given
by

\begin{equation}
    \bm{m} = M \bm{f},
    \label{eq:moments}
\end{equation}
with $M$ the $q \times q$ moment transformation matrix, whose rows are the basis polynomials
evaluated at the discrete velocities, and $\bm{m}$ the corresponding vector of moments. This matrix
is typically constructed from Hermite polynomials or through a Gram-Schmidt orthogonalization
procedure~\cite{LBM_BOOK_2}, applied to $q$ linearly independent polynomials so that $M$ is
invertible. The orthogonality of $M$ can be defined with respect to two inner products, which lead to two different collision operators for the same rates $\bm{s}$. In the \emph{unweighted} basis, the rows of $M$ are orthogonal under the plain sum over the discrete velocities $MM^\top= \mathrm{diag}(\ldots)$, as is customary in hydrodynamic MRT schemes~\cite{LBM_BOOK_2, mrt}. In the \emph{weighted} basis, they are orthonormal under the lattice weights $M\mathrm{diag}(\bm{w})M^\top= I$. Both span the same polynomial basis and assign the same degree $n$ to each moment, but they define different non-equilibrium moments. The weighted basis is linearly stable by construction, unlike the unweighted basis. However, it was observed that the latter typically achieved higher accuracy. Unless stated otherwise, the results below are obtained in the weighted basis. More details on the construction of the MRT moment transformation matrix are presented in Appendix~\ref{app:mrt-d2q9}. 

The collision operator can then be written as

\begin{equation}
    \bm{\Omega}(\vec{x},t) = -M^{-1}SM\left[\bm{f}(\vec{x},t) - \bm{f}^{\rm eq}(\vec{x},t)\right],
    \label{eq:mrt}
\end{equation}
with $S$ the diagonal relaxation matrix, whose entries are the inverse relaxation times $\Delta
t/\tau$ of the individual moments. The entries associated with the first $1+d$ moments (density and
momentum) can be chosen arbitrarily, since these moments are conserved by the collisions. For the
remaining moments, we assign one relaxation rate per moment degree $n$, rather than per individual
moment. All moments of degree $n$ thus share a single rate $s_n = \Delta t/\tau_n$ and relax
isotropically (e.g. all components of the stress tensor relax with the same $\tau_2$), which keeps
the number of free parameters manageable also for the larger stencils. We collect the non-trivial
rates into the vector $\bm{s} = (s_2, \ldots, s_{n_{\max}})^\top$, and denote by $K$ its length,
i.e. the number of non-conserved moment degrees supported by the stencil, which grows with the
stencil size (see Tab.~\ref{tab:lbm_parameters} in Appendix~\ref{app:lbm}).

We remark that, at degree two, this choice ties the trace of the stress tensor to its traceless
part, i.e. it fixes the bulk and shear viscosities to a common value, whereas hydrodynamic MRT
schemes conventionally assign them independent rates~\cite{mrt, LBM_BOOK_2}. This is a modelling
restriction rather than a symmetry of the scheme, and the degree-two rate could be split if the bulk
viscosity were of interest. Furthermore, relaxing the trace of the degree-two moment towards the
isothermal equilibrium removes the thermal energy that Landau damping transfers from the wave to the
particles, so that the total energy is not conserved. In the linear regime considered here, this
effect is of second order in the perturbation amplitude, and therefore negligible.

%%==================================================================================================
\subsection{Differentiable lattice Boltzmann and relaxation-rate optimization}\label{sec:diff-lbm}
%%==================================================================================================

The MRT operator introduced above leaves the relaxation rates $\bm{s}$ as free parameters of the
scheme. Setting them to zero recovers the collisionless VP-LBM; otherwise, they must be chosen so as
to suppress the recurrence without corrupting the physical dynamics. We determine them by numerical
optimization, relying on a fully differentiable implementation of VP-LBM, developed in-house in
PyTorch~\cite{PyTorch} along the lines of existing differentiable lattice Boltzmann
frameworks~\cite{diff_lbm_1, diff_lbm_2}. The gradient of any scalar objective with respect to the
relaxation rates is then obtained by automatic differentiation, backpropagating through a full
rollout of the simulation, i.e. through the whole sequence of time steps. Gradient checkpointing
keeps the memory cost of the rollout tractable, at no loss of accuracy.

To keep the rates in the linearly stable interval $0 < s_n < 2$, i.e. $\tau_n/\Delta t > 1/2$, we
parametrize them as $s_n = 2\sigma(\tilde{s}_n)$, with $\sigma$ the logistic function and
$\tilde{s}_n$ an unconstrained parameter. The rates are initialized at $s_n \simeq 10^{-2}$, so that
the optimization starts from a nearly collisionless state. We remark that, since the rates are
expressed in lattice units, the learned values are specific to the temporal resolution
$\omega_p\Delta t$ at which they are trained.

The objective of the optimization compares the electric potential energy,
\begin{equation}
    E_{\mathrm{pot}}(t) = \frac{1}{2}\varepsilon_0 \int |\vec{E}(\vec{x},t)|^2 \,d\vec{x},
\end{equation}
with that of the PIC reference over a rollout of $\mathcal{T}$ time steps. The absolute amplitude of
$E_{\mathrm{pot}}$ depends on the domain size as well as on conventions specific to the PIC and LBM
codes. Rather than comparing, e.g., energy densities, which would remove only the dependence on the
domain size, we normalize each trajectory by its own maximum, which lies well above the PIC noise
level and absorbs all constant prefactors at once:

\begin{align}
    \hat{E}_{\mathrm{pot}}^{\mathrm{PIC}}(t) &=
        \frac{E_{\mathrm{pot}}^{\mathrm{PIC}}(t)}
             {\max E_{\mathrm{pot}}^{\mathrm{PIC}}}, \label{eq:epot_norm_pic} \\[4pt]
    \hat{E}_{\mathrm{pot}}^{\mathrm{LBM}}(t) &=
        \frac{E_{\mathrm{pot}}^{\mathrm{LBM}}(t)}
             {\max E_{\mathrm{pot}}^{\mathrm{LBM}}\big|_{\boldsymbol{s}=\boldsymbol{0}}}. \label{eq:epot_norm_lbm}
\end{align}

For the LBM trajectory, the maximum is taken from the collisionless rollout ($\bm{s} = \bm{0}$), so
that the normalization does not depend on the rates being optimized. The loss is then defined as the
root-mean-square relative deviation between the normalized energies,
\begin{equation}
    \delta(\mathcal{T}) = \sqrt{
        \frac{1}{\mathcal{T}} \int_{0}^{\mathcal{T}}
        \left(
            \frac{\hat{E}^{\mathrm{LBM}}_{\mathrm{pot}}(t) - \hat{E}^{\mathrm{PIC}}_{\mathrm{pot}}(t)}
                 {\hat{E}^{\mathrm{PIC}}_{\mathrm{pot}}(t)}
        \right)^{2} dt
    } .
    \label{eq:rmse}
\end{equation}

Since the deviation is measured relative to $\hat{E}^{\mathrm{PIC}}_{\mathrm{pot}}(t)$, the loss
strongly penalizes phase mismatches near the nodes of the oscillation, where the potential energy is
small, and therefore targets the oscillation frequency. Away from the nodes, it measures the
relative amplitude error, weighting early and late times equally, and therefore targets the damping
rate. During training, we fix $\mathcal{T} = 400$ time steps, which corresponds to $\omega_p \mathcal{T} \approx 12.6$ at the training resolution $\omega_p\Delta t \simeq 3.2\times10^{-2}$. In what follows, we label
$\delta$ by the physical horizon $\omega_p \mathcal{T}$; results evaluated over longer intervals, e.g.
$\delta(\omega_p \mathcal{T} = 19.0)$, also test the agreement beyond the training horizon.

We consider two variants of the optimization, sketched in Fig.~\ref{fig:differ-lbm}. In the first,
the vector $\bm{s}$ is optimized directly for a single target regime (Fig.~\ref{fig:differ-lbm}(a)).
Since repeating this procedure at every wavenumber would be impractical, in the second variant we
parametrize the rates by a small neural network, $\bm{s} = \mathcal{F}_{\bm{w}}(k\lambda_D)$, and
optimize the network weights $\bm{w}$ instead (Fig.~\ref{fig:differ-lbm}(b)). The network is a
multilayer perceptron with two hidden layers of 64 neurons and $\tanh$ activations, which maps the
dimensionless wavenumber $k\lambda_D$ to the corresponding set of relaxation rates. A single
training run thus yields rates that vary smoothly with $k\lambda_D$, while training on several
wavenumbers at once mitigates overfitting to any single damping rate.

The reference dataset consists of 100 PIC runs, equally spaced in the range $0.07 \lesssim
k\lambda_D \lesssim 0.76$. The network is trained only on the 38 trajectories with $k\lambda_D >
0.5$, since smaller wavenumbers require larger grids, and hence more memory, and already belong to
the fluid regime. Of these trajectories, 30 are used for training, while the remaining 8,
distributed across the training window, are withheld from the optimization and used to monitor
generalization. After training, we evaluate the network on a grid of 100 wavenumbers spanning the
full range of the dataset, none of which coincides with a training wavenumber, so that the
predictions are interpolations inside the training window and extrapolations for $k\lambda_D < 0.5$.
At each of these wavenumbers, we performed an additional PIC simulation, with the same numerical
parameters as the reference runs, against which the error is measured.

Both variants employ the Adam optimizer~\cite{adam_cite} with a cosine-annealing schedule of the
learning rate~\cite{cosine_annealing_cite}. The only exception is the direct optimization in the weighted basis, for which a hyperparameter search showed that maintaining a constant learning rate yields lower losses. The optimization parameters are listed in
Tab.~\ref{tab:mrt-training}. The PyTorch implementation is used for training only. The optimized
rates are then transferred to a production code written in C/OpenACC (see
Sec.~\ref{sec:performance}), which is used for all the results presented in this work. For identical
rates, the two implementations yield the same electric potential energy up to round-off errors.

\begin{table}
\caption{Parameters of the direct and of the neural-network-based optimization.
$K$ is the number of independent relaxation rates of the stencil, i.e.\ the
number of non-conserved moment degrees.}
\label{tab:mrt-training}
\begin{ruledtabular}
\begin{tabular}{lcc}
 & Direct & Neural network \\
\hline
Initial learning rate & $2\times10^{-2}$ & $10^{-3}$ \\
Learning-rate schedule & cosine\footnote{In the unweighted basis. In the
  weighted basis, the learning rate of the direct optimization is kept
  constant at its initial value, which gave lower losses in a
  hyperparameter search.} & cosine \\
Final learning rate & $2\times10^{-5}$ & $10^{-5}$ \\
Optimizer steps & 300 & 200 \\
Optimized variables & $\bm{s}$ & $\bm{w}$ \\
Number of parameters & $K$ & $65K+4288$ \\
Training wavenumbers & 1 & 30 \\
\end{tabular}
\end{ruledtabular}
\end{table}

\begin{figure*}[tb]
    \centering
    \includegraphics[width=\textwidth]{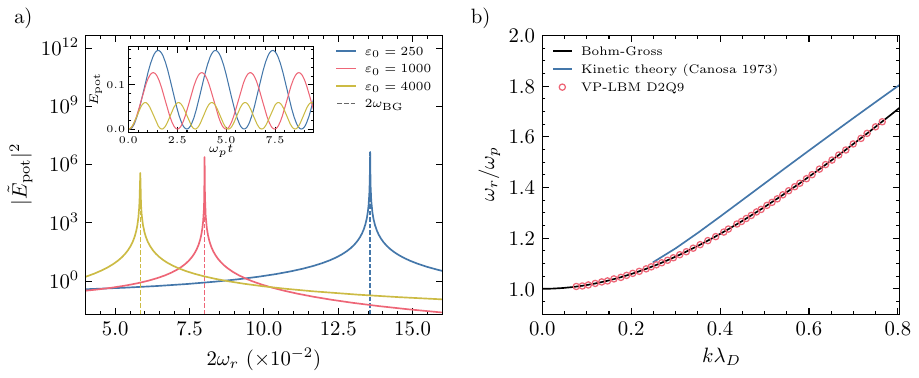}
    \caption{Langmuir waves simulated with collisionless VP-LBM using D2Q9. (a)~Power spectrum of the
    potential energy $|\tilde{E}_{\mathrm{pot}}|^2$ for $\varepsilon_0 = 250$ (blue), $1000$ (red), and $4000$ (yellow); dashed vertical lines mark the corresponding Bohm-Gross frequencies $2\omega_{\mathrm{BG}}$. Inset: time series $E_{\mathrm{pot}}(t)$ showing undamped oscillation at $2\omega_{\mathrm{BG}}$. (b)~Dispersion relation, with the wavenumber varied through the domain size, $L_x = 150$--$1500$, at fixed $\varepsilon_0 = 1000$. Red circles: VP-LBM measurements; black line: Bohm-Gross relation; blue line: kinetic dispersion relation, Eq.~\eqref{eq:dispersion}, numerically computed by Canosa~\cite{dispersion_true}. VP-LBM with the D2Q9 stencil follows the fluid (Bohm-Gross) branch over the entire range.}
    \label{fig:langmuir-comb}
\end{figure*}

%%==================================================================================================
\section{Results}\label{sec:results}
%%==================================================================================================
%
In this section, we present a sequence of numerical tests of increasing difficulty, each isolating
one aspect of the method. In Sec.~\ref{sec:Fluid}, we use Langmuir waves to show that collisionless
VP-LBM recovers the fluid limit, and that the smallest stencil cannot go beyond it. In
Sec.~\ref{sec:landau-damping}, we move to Landau damping, the simplest purely kinetic effect, and
show that larger stencils capture it, but only until the onset of recurrence. In
Sec.~\ref{sec:landau-regularization}, we show that learned MRT collisions overcome this limitation,
first with rates optimized for a single wavenumber, which we compare with the BGK operator and test
at different resolutions, and then with network-predicted rates over a range of wavenumbers.
Finally, in Sec.~\ref{sec:performance}, we compare the computational cost of VP-LBM with that of
PIC.

Although Langmuir waves and Landau damping are inherently one-dimensional (1D) phenomena, we perform
the simulations in a two-dimensional (2D) setup, in which the wavevector can be oriented at an
arbitrary angle with respect to the lattice. This exposes the anisotropy of the discrete velocity
set, which a 1D setup would hide, and which is relevant for the multidimensional problems the method
is aimed at. The corresponding 1D simulations are reported in Appendix~\ref{app:add-res}. In all
cases, the system is initialized in Maxwellian equilibrium, with uniform density $\rho=1$ and a
small sinusoidal velocity perturbation along a direction at an angle $\theta$ with the $x$-axis,

\begin{equation}
\vec{u}(x,y) = \alpha
\begin{pmatrix}
\cos\theta \\
\sin\theta
\end{pmatrix}
\sin\!\left[k(x\cos\theta + y\sin\theta)\right],
\end{equation}
with $\alpha = 10^{-2}$ the perturbation amplitude. In 1D, the perturbation reduces to $u =
\alpha\sin(kx)$.

In the linear regime and at fixed resolution $\omega_p\Delta t$, the physical regime is fully
characterized by the dimensionless wavenumber $k\lambda_D$, so that 1D and 2D simulations with the
same $k\lambda_D$ describe the same physical configuration. Since $c_s$ is fixed by the stencil,
Eq.~\eqref{eq:cs-constraint} implies that, at fixed $\omega_p$, different stencils come with
different Debye lengths in lattice units. A prescribed regime is therefore accessed by adjusting the
wavenumber through the domain size,

\begin{equation}
  L_x = \frac{2 \pi c_s}{\omega_p \, (k \lambda_D) \cos\theta} ,
  \qquad
  L_y = \frac{2 \pi c_s}{\omega_p \, (k \lambda_D) \sin\theta},
  \label{eq:lx-scaling}
\end{equation}
so that larger stencils, having a larger $c_s$, require proportionally larger domains. For
$\theta=0$, the perturbation does not depend on $y$, and $L_y$ can be chosen freely (quasi-1D
configuration); the case $\theta = 90\degree$ follows analogously, with the roles of $x$ and $y$
interchanged.

%%==================================================================================================
\subsection{Fluid regime: Langmuir waves}\label{sec:Fluid}
%%==================================================================================================

\begin{figure*}[tb]
    \centering
    \includegraphics[width=\textwidth]{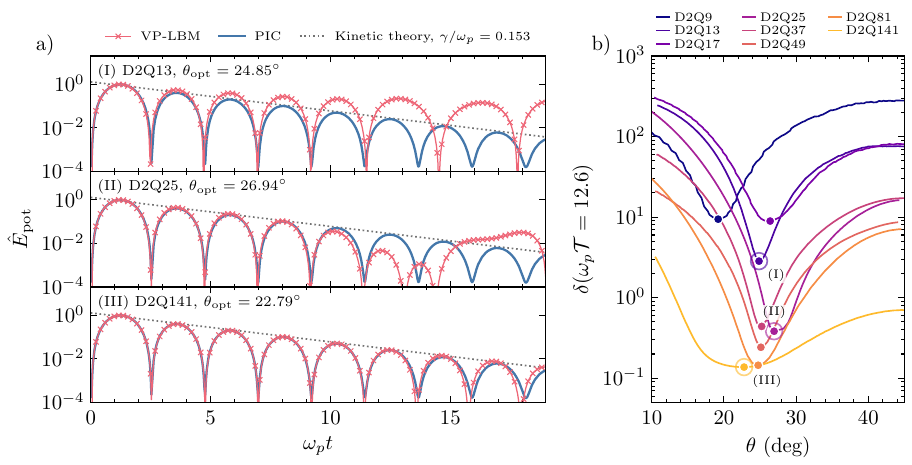}
    \caption{Landau damping simulated with collisionless VP-LBM for $k\lambda_D = 0.5$. (a) Normalized electric potential energy as a function of $\omega_p t$ for D2Q13 (I), D2Q25 (II), and D2Q141 (III), each at its optimal perturbation angle $\theta_{\text{opt}}$, the minimum of the corresponding curve in (b). Red crosses: VP-LBM results. Solid blue curves: reference PIC simulation with $N_p = 2 \times 10^{8}$ particles. Dotted grey line: decay given by the kinetic damping rate $\gamma/\omega_p = 0.153$, computed numerically by Canosa~\cite{dispersion_true}. (b) Root-mean-square relative deviation $\delta(\omega_p \mathcal{T}=12.6)$ to the reference PIC simulation, as a function of the perturbation angle $\theta$ for stencils of increasing size. Dots mark the minimum of each curve. The strong dependence of $\delta$ on $\theta$ reflects the anisotropy of the discrete velocity stencils. Larger stencils generally reduce the error by around two orders of magnitude, yet at large times deviate from the reference solution due to numerical recurrence.}
    \label{fig:landau-damping}
\end{figure*}

We first consider collisionless VP-LBM with the conventional D2Q9 stencil and a perturbation along
the $x$-axis ($\theta=0\degree$). We take a domain of $L_x \times L_y = 256 \times 32$ nodes and
three values of the vacuum permittivity, $\varepsilon_0 \in \{250, 1000, 4000\}$, corresponding to
plasma frequencies $\omega_p \in \{6.3, 3.2, 1.6\} \times 10^{-2}$ and Debye lengths $\lambda_D \in
\{9.13, 18.26, 36.51\}$, both well resolved on the lattice, and to $k\lambda_D \simeq \{0.22, 0.45,
0.90\}$. Each run is integrated for $5 \times 10^{5}$ time steps, and the power spectrum
$|\tilde{E}_{\mathrm{pot}}|^2$ of the electric potential energy is shown in
Fig.~\ref{fig:langmuir-comb}(a). Since $E_{\mathrm{pot}}$ is quadratic in the electric field, it
oscillates at twice the wave frequency. For all three permittivities, the spectral peak coincides,
within the spectral resolution, with $2\omega_{\mathrm{BG}}$, with $\omega_{\mathrm{BG}}$ the
Bohm-Gross frequency of Eq.~\eqref{eq:bohm-gross}, and the time series shows an undamped harmonic
oscillation.

To map out the full dispersion relation, we fix $\varepsilon_0 = 1000$ ($\omega_p = 3.2 \times
10^{-2}$, $\lambda_D = 18.26$) and vary the wavenumber through the domain size, from $L_x \times L_y
= 150 \times 32$ to $1500 \times 32$, which spans the range $0.07 \lesssim k\lambda_D \lesssim
0.76$. The frequencies measured from the peak of the spectrum, shown in
Fig.~\ref{fig:langmuir-comb}(b), agree with $\omega_{\mathrm{BG}}$ to within 0.2\% over the entire
range, i.e. well beyond the long-wavelength regime in which the Bohm-Gross
relation is physically valid. For comparison, Fig.~\ref{fig:langmuir-comb}(b) also reports the real
frequency obtained from the kinetic dispersion relation, Eq.~\eqref{eq:dispersion}, by
Canosa~\cite{dispersion_true}, which departs from the Bohm-Gross curve already at $k\lambda_D \simeq
0.25$, where Landau damping becomes non-negligible. Neither the kinetic frequency shift nor any
damping is observed in the VP-LBM simulations.

This behaviour is a direct consequence of the stencil. Along the $x$-axis, D2Q9 reduces to the three
velocities $c_x \in \{0, \pm1\}$, for which $c_x^3 = c_x$. The third-order moment therefore
coincides with the momentum, and the moment hierarchy closes exactly at second order. The resulting
scheme is dynamically equivalent to the adiabatic fluid model with $C_p/C_V = 3$ discussed in
Sec.~\ref{sec:theory}, whose dispersion relation coincides with the Bohm-Gross relation at all
wavenumbers and exhibits no damping. The D2Q9 stencil thus captures the fluid regime, but none of
the kinetic content of the Vlasov equation.
 
\subsection{Kinetic regime: Landau damping}\label{sec:landau-damping}

\begin{figure*}[t]
    \centering
    \includegraphics[width=\textwidth]{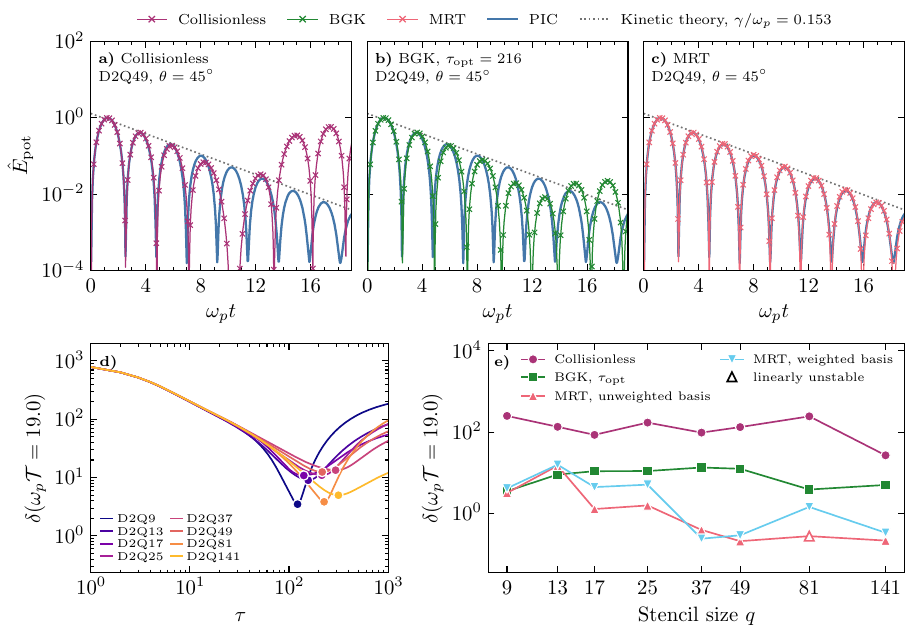}
    \caption{Landau damping at $k\lambda_D = 0.5$ simulated with VP-LBM. Panels (a)--(c) show the normalized electric potential energy for the D2Q49 stencil for an initial perturbation angle of $\theta=45 \degree$, compared against a reference PIC simulation (solid blue) and the kinetic-theory damping rate $\gamma/\omega_p = 0.153$ computed by Canosa~\cite{dispersion_true}. (a) Collisionless VP-LBM, which departs from the reference once numerical recurrence sets in. (b) VP-LBM with BGK collisions, with $\tau=216$, taken from the parameter scan in (d). (c) VP-LBM with learned MRT collisions in the unweighted basis, with the relaxation-rate vector $\bm{s}$ obtained by direct differentiable optimization; the agreement with PIC holds over the full simulated interval. (d) Root-mean-square relative deviation $\delta(\omega_p\mathcal{T}=19.0)$ as a function of $\tau$ for the BGK scheme and all stencils; filled markers indicate the minimum of each curve, defining $\tau_{\text{opt}}$ as used in panel (b). (e) Root-mean-square relative deviation $\delta(\omega_p \mathcal{T}=19.0)$ versus stencil size $q$ for the collisionless, BGK and MRT schemes, with the MRT rates trained in the unweighted (upward triangle) and weighted (downward triangle) basis. The hollow marker indicates the only linearly unstable rate set, D2Q81 in the unweighted basis. Increasing the stencil size provides no significant improvement for BGK, whereas the MRT error decreases by more than an order of magnitude.}
    \label{fig:landau-damping-recurence}
\end{figure*}

\begin{figure*}[tb]
    \centering
    \includegraphics[width=\textwidth]{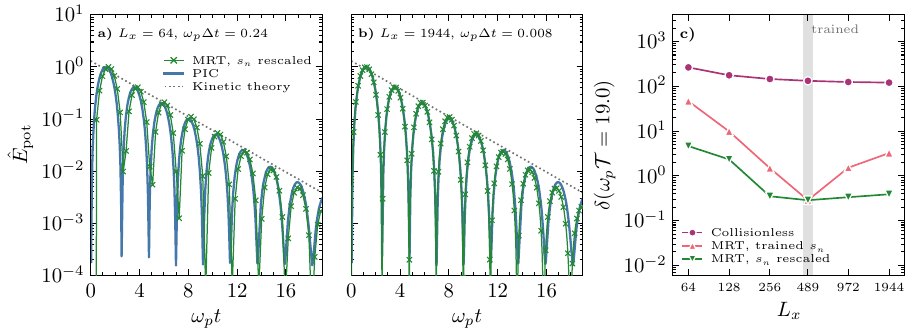}
    \caption{Transfer of the learned MRT relaxation rates to other resolutions, for Landau damping at $k\lambda_D = 0.5$ with the D2Q49 stencil. The rates are trained at $L_x = 489$ (grey band in (c)) and transferred to other resolutions through Eq.~\eqref{eq:rate_rescaling}; the domain size is adjusted through Eq.~\eqref{eq:lx-scaling} to keep $k\lambda_D$ fixed. (a), (b) Normalized electric potential energy at the coarsest ($L_x=64$, $\omega_p \Delta t = 0.24$) and finest ($L_x = 1944$, $\omega_p \Delta t= 0.008$) resolutions, using the rescaled rates (green crosses), compared with PIC (solid blue) and the kinetic-theory damping rate (dotted). (c) Root-mean-square relative deviation $\delta(\omega_p \mathcal{T}=19.0)$ versus domain size $L_x$ for the collisionless scheme, the trained rates applied unchanged, and the rescaled rates.}
    \label{fig:rescaling-test}
\end{figure*}

To capture Landau damping, we replace D2Q9 with larger velocity sets, which offer more discrete
velocities to represent the underlying kinetic dynamics. Specifically, we consider the D2Q13, D2Q17,
D2Q25, D2Q37, D2Q49, D2Q81 and D2Q141 stencils described in Appendix~\ref{app:lbm}. We remark that
the stencil size $q$ and the quadrature degree are not equivalent measures of the velocity
resolution (see Tab.~\ref{tab:lbm_parameters} in Appendix~\ref{app:lbm}); for instance, D2Q25 integrates exactly polynomials
of the same degree as D2Q9. All kinetic simulations use $\varepsilon_0 = 1000$ ($\omega_p \simeq
3.2\times10^{-2}$) and $k\lambda_D = 0.5$, for which the kinetic damping rate is $\gamma/\omega_p =
0.153$~\cite{dispersion_true}. Since $\lambda_D$ differs among stencils, the domain size is set
according to Eq.~\eqref{eq:lx-scaling}.

Besides the stencil, we vary the angle $\theta$ between the wavevector and the $x$-axis from
$10\degree$ to $45\degree$. At variance with the continuous velocity space, which is isotropic, a
discrete stencil samples only a finite set of directions, some of which are represented more densely
than others. Owing to the symmetries of the stencils, any orientation is equivalent to one in the
range $0\degree \le \theta \le 45\degree$, while angles below $10\degree$ are excluded, since they
require rapidly increasing domain sizes.

We compare VP-LBM with a reference PIC simulation (Appendix~\ref{app:pic}) with $N_p = 2 \times
10^8$ particles on a fixed $n_x \times n_y = 512 \times 512$ grid. The PIC code employs the same
unit system as VP-LBM, but keeps the grid fixed and sets $k\lambda_D$ by tuning the temperature.
Particles are initialized uniformly in space with Maxwellian velocities, and the velocity
perturbation is then applied according to the position of each particle. The discrepancy between the
two methods is measured by the root-mean-square relative deviation $\delta(\omega_p \mathcal{T}=12.6)$ of
Eq.~\eqref{eq:rmse}.

Fig.~\ref{fig:landau-damping}(a) shows that, for sufficiently large stencils, the normalized
electric potential energy obtained with VP-LBM agrees well with the PIC reference at early times. As
the wave damps, however, noticeable discrepancies develop, owing to the numerical recurrence
discussed in Sec.~\ref{sec:collisional_reg}. Increasing the number of discrete velocities delays the
recurrence and improves the agreement with the reference, as shown in
Fig.~\ref{fig:landau-damping}(b), which reports $\delta$ as a function of $\theta$ for all stencils.
The minimum error generally decreases with the stencil size, from $\delta=9.63$ for D2Q9 to
$\delta=1.37 \times 10^{-1}$ for D2Q141.

The one exception is D2Q17, which performs markedly worse than the smaller D2Q13. We attribute this
to a gap in the velocity space of D2Q17 near the resonant phase velocity $\omega_r/k \approx
2.83\,c_s$~\cite{dispersion_true}, i.e. approximately $1.7$--$1.8$ lattice units for these two stencils.
Indeed, D2Q17 lacks the $(2,0)$ and $(2,1)$ shells, whereas D2Q13 includes the $(2,0)$ shell. As a
result, the collapsed 1D version of D2Q17 carries a weight of only $1.6\times10^{-4}$ at $|c_x|=2$
(Tab.~\ref{tab:lbm_parameters_1d} in Appendix~\ref{app:lbm}), i.e. the velocities closest to the resonance are nearly empty, in spite of the larger number of directions.

The accuracy also depends strongly on the orientation of the perturbation, with pronounced minima of
$\delta$ at specific angles, which reflect the intrinsic anisotropy of the discrete velocity space.
Both observations point to a fundamental limitation of collisionless VP-LBM, namely that a small set
of discrete velocities cannot represent the underlying kinetic physics accurately. This calls for a
mechanism that embeds the unresolved kinetic physics within the finite stencil, which is precisely
the aim of the learned MRT collisions discussed next.

\subsection{Kinetic regime: Landau damping with learned MRT collisions}\label{sec:landau-regularization}

\begin{figure*}[tb]
    \centering
    \includegraphics[width=\textwidth]{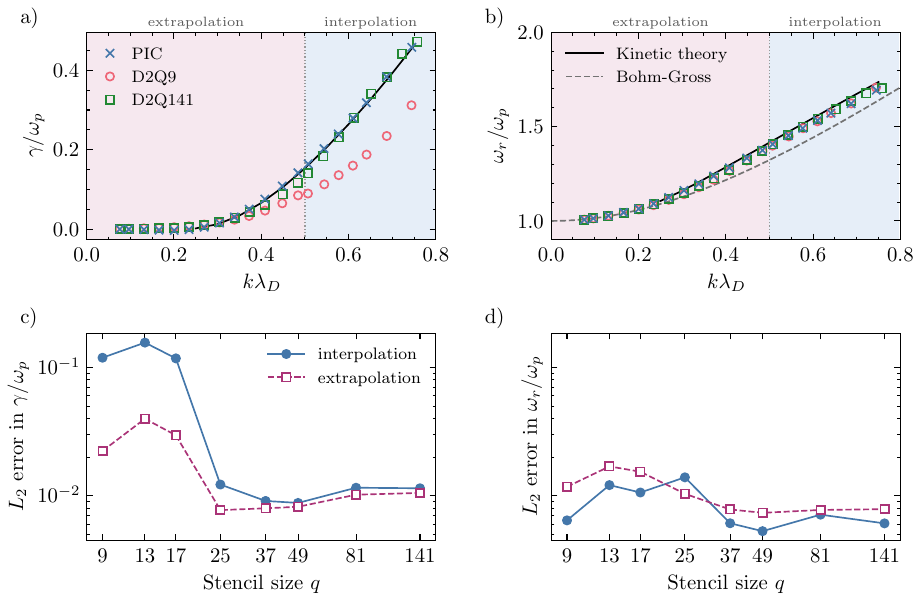}
    \caption{Dispersion relation of Langmuir waves obtained from VP-LBM simulations with relaxation rates predicted by the neural-network-based optimization. (a) Landau damping rate $\gamma/\omega_p$ and (b) oscillation frequency $\omega_r/\omega_p$ as a function of $k\lambda_D$ for the smallest (D2Q9, red circles) and largest (D2Q141, green squares) stencils considered, compared with PIC reference data (blue crosses). The black solid line is the solution of the kinetic dispersion relation, Eq.~\eqref{eq:dispersion}, computed numerically by Canosa~\cite{dispersion_true}. (c), (d) Absolute root-mean-square error $L_2$ of the VP-LBM damping rate (c) and oscillation frequency (d) relative to the PIC results, as a function of the stencil size. Blue circles represent the interpolation error obtained for $k\lambda_D> 0.5$, while magenta squares represent the extrapolation error for $k\lambda_D < 0.5$. The frequency is already captured accurately by the D2Q9 stencil, whereas the damping rate error drops by roughly an order of magnitude and requires at least the D2Q25 stencil to accurately embed the unresolved physics.
    }
    \label{fig:landau-disp}
\end{figure*}

\begin{figure*}[tb]
    \centering
    \includegraphics[width=\textwidth]{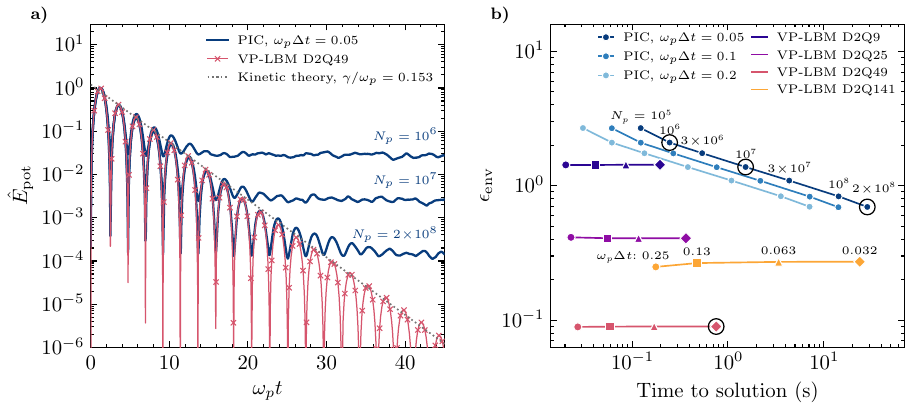}
    \caption{Accuracy and cost of VP-LBM and PIC for Landau damping at $k\lambda_D = 0.5$, 
            starting from a velocity perturbation of amplitude $0.1\,v_{\rm th}$, 
            with $v_{\rm th}$ the thermal speed. 
            (a) Normalized electric potential energy for VP-LBM with the D2Q49 stencil 
            at $\omega_p \Delta t \simeq 0.032$ (pink line), and for PIC on 
            a $64 \times 64$ grid ($\lambda_D/\Delta x \simeq 3.6$) 
            at $\omega_p \Delta t = 0.05$ with $N_p = 10^6$, $10^7$ and $2 \times 10^8$ 
            particles (blue lines). The dotted grey line corresponds to the kinetic-theory 
            damping rate $\gamma/\omega_p = 0.153$, and coincides, past the initial transient, 
            with the envelope of the exact solution of the linearized Vlasov-Poisson 
            initial-value problem, against which the error in (b) is measured. The phase error, to which this measure is insensitive, is small and comparable for the two methods. 
            (b) Error $\epsilon_{\mathrm{env}}$, Eq.~\eqref{eq:env-error}, as a function of the 
            time to solution on an NVIDIA GH200 GPU. Blue lines: PIC on the grid of (a), 
            with each line connecting simulations at fixed $\omega_p \Delta t$ and increasing $N_p$, 
            as labelled. Remaining lines: VP-LBM, with each line connecting simulations 
            with the same stencil on domains of increasing size; markers denote $\omega_p \Delta t$, 
            whose values are reported along the D2Q141 line. Circles mark the simulations shown in (a).}
    \label{fig:landau-perf}
\end{figure*}

We now retain the configuration of the previous section, with $k\lambda_D = 0.5$, and add the MRT
collisions introduced in Sec.~\ref{sec:collisional_reg}. We consider $\theta = 45\degree$, i.e. a wavevector along the diagonal. This orientation is among 
the worst-performing angles across all stencils (see Fig.~\ref{fig:landau-damping}(b)), which
provides a stringent test of the ability of the method to embed the unresolved physics. While larger errors are observed at the smallest angles ($\theta < 15\degree$), the $\theta = 45\degree$ orientation represents a genuine two-dimensional case, in contrast to quasi-one-dimensional configurations of $\theta < 15\degree$.

The MRT relaxation rates are obtained with the differentiable procedure of Sec.~\ref{sec:diff-lbm},
applied directly to the vector $\bm{s}$ for this single target regime, i.e. without a neural
network. For comparison, we also consider BGK collisions, for which the single relaxation time
$\tau$ is determined through a parameter scan. The scan is shown in
Fig.~\ref{fig:landau-damping-recurence}(d), which reports $\delta(\omega_p \mathcal{T}=19.0)$ as a function of $\tau$ for all stencils; for D2Q49, the optimal value is $\tau_{\text{opt}} = 216$.

Fig.~\ref{fig:landau-damping-recurence}(a)--(c) compares collisionless VP-LBM, VP-LBM with BGK
collisions and VP-LBM with learned MRT collisions, all with the D2Q49 stencil. The collisionless
simulation exhibits numerical recurrence, and optimal BGK collisions reduce the error by about one
order of magnitude, whereas with learned MRT collisions the agreement with the PIC reference holds
over the full simulated interval, including beyond the training horizon $\omega_pT = 12.6$.

Fig.~\ref{fig:landau-damping-recurence}(e) reports $\delta(\omega_p \mathcal{T}=19.0)$ for the three schemes as a function of the stencil size, with the MRT rates trained in both bases. For the two smallest stencils, D2Q9 and D2Q13, BGK and MRT
collisions attain similar errors, and for D2Q13 the MRT error is even slightly higher. We see two
reasons for this. First, gradient descent, started from the nearly collisionless initialization, may
get trapped in a local minimum, whereas the one-dimensional BGK scan finds the global optimum within
its restricted family. Second, the BGK rate is selected on $\delta(\omega_p \mathcal{T}=19.0)$, whereas the MRT
rates are trained on $\delta(\omega_p \mathcal{T}=12.6)$. From D2Q17 onwards, the ordering is reversed, and the
two schemes behave qualitatively differently. The BGK error remains essentially independent of the
stencil size, whereas the MRT error decreases by more than an order of magnitude between D2Q9 and
D2Q141. Already for relatively compact stencils, such as D2Q25, MRT collisions suppress the
recurrence and recover the linear kinetic response, whereas BGK collisions do not. A single
relaxation rate, however optimally chosen, leaves no freedom to embed the unresolved physics.

Next, we ask whether the learned rates transfer to other numerical resolutions, or whether they must
be retrained for every grid. Since the rates $s_n = \Delta t/\tau_n$ are expressed in lattice units,
a single set of values cannot be expected to represent the same physics at a different temporal
resolution $\omega_p\Delta t$. To test this, we keep the configuration of
Fig.~\ref{fig:landau-damping-recurence}(c) fixed (D2Q49, $\theta = 45\degree$, $k\lambda_D = 0.5$)
and change only the resolution, by varying $\omega_p$ through $\varepsilon_0$. Since $c_s$ is fixed,
the Debye length in lattice units changes accordingly (see Eq.~\eqref{eq:cs-constraint}), and the
domain size is adjusted through Eq.~\eqref{eq:lx-scaling} to keep $k\lambda_D = 0.5$. The physical
problem is thus unchanged, but it is resolved with a different number of grid points per Debye
length and of time steps per plasma period, which are tied by $\lambda_D/\Delta x =
c_s/(\omega_p\Delta t)$, while the velocity discretization is not affected. We consider $L_x = L_y
\in \{64, 128, 256, 489, 972, 1944\}$, spanning $0.008 \lesssim \omega_p\Delta t \lesssim 0.24$ and
$3.6 \lesssim \lambda_D/\Delta x \lesssim 109$, with $L_x = 489$ the training configuration.

In physical units, the unresolved velocity-space dynamics that the MRT operator compensates for is
the same at every resolution. It is then natural to require that the relaxation times
$\tau_n$ of the lattice scheme, rather than the lattice rates $s_n$, be invariant in units of $1/\omega_p$, so
that rates $s_n^{(0)}$ trained at a resolution $(\omega_p\Delta t)_0$ are transferred to a new
resolution as

\begin{equation}
    \frac{1}{s_n} - \frac{1}{2} = \frac{(\omega_p\Delta t)_0}{\omega_p\Delta t}
    \left(\frac{1}{s_n^{(0)}} - \frac{1}{2}\right).
    \label{eq:rate_rescaling}
\end{equation}

The results are shown in Fig.~\ref{fig:rescaling-test}. Panels (a) and (b) show the normalized
electric potential energy obtained with the rescaled rates at the coarsest and at the finest
resolution. At the finest resolution, VP-LBM follows the PIC reference over the full simulated
interval, even though the rates were trained on a grid four times coarser; at the coarsest
resolution, nearly eight times coarser than the training grid, the damped oscillation is still well
captured. Panel (c) compares $\delta(\omega_p \mathcal{T}=19.0)$ across all resolutions for the collisionless
scheme, for the trained rates applied unchanged, and for the rescaled rates. The collisionless error
remains of the order of $10^2$ at every resolution, consistent with unresolved dynamics that do not
depend on it, while the trained rates applied unchanged perform well only close to the training
resolution. With the rescaling, the error stays at the level of the training configuration, $\delta
\lesssim 0.4$, for all $L_x \geq 256$, i.e. from twice coarser to four times finer than the training
grid, a factor of eight in $\omega_p\Delta t$, with no retraining. Only on the two coarsest grids
does the error increase, to $\delta \approx 2$--$4$, which is still about two orders of magnitude
below the collisionless scheme. For $L_x = 64$, $\omega_p\Delta t$ exceeds the time-step limit
$\omega_p\Delta t \lesssim 0.2$, which applies to PIC as well (Appendix~\ref{app:pic}), and the
rescaling can no longer compensate for the discretization error of the underlying scheme.

Finally, we revisit the full dispersion relation of Sec.~\ref{sec:Fluid}. Rather than performing a
separate optimization at every wavenumber, we employ the neural-network-based optimization of
Sec.~\ref{sec:diff-lbm}, which maps $k\lambda_D$ to the corresponding rates and covers the entire
range at once. The predicted rates, reported in Appendix~\ref{app:add-res}, vary smoothly with
$k\lambda_D$, and the rates of different moment degrees differ by up to two orders of magnitude,
consistent with the failure of a single BGK rate observed above. Using these rates, we perform
VP-LBM simulations and extract the damping rate $\gamma$ and the frequency $\omega_r$ from the
maxima of $E_{\text{pot}}$ over the training horizon $\mathcal{T} = 400$. To avoid initialization effects and
contamination from PIC noise, we discard the first maximum and all maxima below $10^{-3}$.

Fig.~\ref{fig:landau-disp}(a) and (b) show the results for the smallest and the largest stencils,
D2Q9 and D2Q141, while the other stencils are reported in Appendix~\ref{app:add-res}. Panels (c) and
(d) report the absolute root-mean-square error $L_2$ between the VP-LBM and PIC dispersion curves,
$\gamma/\omega_p$ and $\omega_r/\omega_p$, as a function of the stencil size. The error in
$\omega_r$ is already small for D2Q9, and decreases only marginally with the stencil size,
consistent with panel (b), in which the D2Q9, D2Q141 and PIC frequencies lie close to each other.
We remark that, for $k\lambda_D > 0.5$, all three deviate slightly from the kinetic prediction by
Canosa~\cite{dispersion_true}. We attribute this deviation to the PIC reference, in which these
strongly damped waves reach the statistical noise floor within the fit window, in spite of the large
number of particles. Since the relaxation rates are learned from these trajectories, VP-LBM inherits
the same offset.

The damping rate depends much more strongly on the stencil size, with the error decreasing by about
one order of magnitude between D2Q9 and D2Q141. For D2Q9, whose collisionless dynamics are purely
fluid (Sec.~\ref{sec:Fluid}), the learned rates effectively act as a wavenumber-dependent fluid
closure, analogous in spirit to the Hammett-Perkins closure~\cite{Hammet_Perkins}; only for the
larger stencils does the kinetic content of the scheme itself contribute to the damping.

We emphasize that none of the VP-LBM results in Fig.~\ref{fig:landau-disp} are obtained at a
training wavenumber. Within the training window, the network interpolates between training points,
whereas for $k\lambda_D < 0.5$ its predictions are extrapolations. For $k\lambda_D \lesssim 0.3$,
the damping is very weak, and the dynamics is close to the fluid limit, so that the accuracy there is
a weak test of the learned rates. The intermediate range $0.3 \lesssim k\lambda_D < 0.5$, in which
damping is appreciable, but no training data is used, provides a more meaningful test, and indicates
that the mapping from $k\lambda_D$ to the relaxation rates generalizes beyond the training window.
Together with the smooth dependence of the learned rates on $k\lambda_D$
(Fig.~\ref{fig:relaxation-rates}), this suggests that the network captures the underlying parametric
dependence, rather than memorizing individual trajectories.

In summary, VP-LBM with learned MRT collisions accurately captures the linear kinetic response of
the Vlasov-Poisson system by embedding the unresolved phase-space dynamics in the relaxation rates
of the collision operator. Whereas collisionless VP-LBM requires ever finer velocity discretizations
to delay the onset of recurrence, the present approach removes this requirement by representing,
rather than resolving, the fine-scale structures generated by Landau damping. From D2Q25 onwards,
quantitative agreement with the kinetic references is retained over the full simulated interval and
over the entire range of $k\lambda_D$ considered, for both the damping rate and the oscillation
frequency, whereas the smaller stencils systematically underdamp the wave at large $k\lambda_D$.

\subsection{Performance: VP-LBM versus PIC}\label{sec:performance}
Finally, we compare the computational cost of VP-LBM with that of PIC. Both codes share the same
code base: they are written in C with the same data layout, parallelized for GPU execution with
OpenACC, and run in double precision on a single NVIDIA GH200 GPU. Both solve the Poisson equation
with the same spectral solver, and the reported timings include all kernels and the field solve, but
no I/O.

A meaningful comparison must account for the fact that the two methods are controlled by different
discretization parameters. The accuracy of PIC is set by the total number of particles, which
determines the noise level, while the grid and the time step can be chosen as coarse as the scheme
allows, i.e. $\omega_p\Delta t \lesssim 0.2$ and $\lambda_D/\Delta x \gtrsim 2$
(Appendix~\ref{app:pic}). The accuracy of VP-LBM is instead set by the stencil, while the resolution
can be coarsened by rescaling the relaxation rates.

We therefore compare the accuracy of the two methods against their time to solution, i.e. the
wall-clock time needed to reach $\omega_p \mathcal{T} = 45$, letting each method run at its own
discretizations. For PIC, we vary the total number of particles, $10^5 \leq N_p \leq 2\times10^8$,
the grid, $n_x = n_y \in \{32, 64, 128, 489\}$, i.e. from $\lambda_D/\Delta x \simeq 1.8$ to $27.5$,
and the time step, $\omega_p\Delta t \in \{0.05, 0.1, 0.2\}$, together with the value
$\omega_p\Delta t \simeq 0.032$ of the PIC reference on the finest grid. For VP-LBM, we vary the
stencil and, for each stencil, the resolution, by coarsening the training grid by factors of two,
four and eight, so that $0.032 \lesssim \omega_p\Delta t \lesssim 0.25$, with the relaxation rates
rescaled as in Sec.~\ref{sec:landau-regularization}. Here we employ the rates trained in the unweighted basis, which are the most accurate (Fig.~\ref{fig:landau-damping-recurence}), and restrict the comparison to the stencils whose rescaled rates are linearly stable at all resolutions considered. 

Since PIC is one of the methods under assessment, it cannot serve as the reference, and an unbiased
measure of accuracy is required. We therefore compare both methods with the exact solution of the
linearized Vlasov-Poisson initial-value problem, $\hat{E}^{\mathrm{lin}}_{\mathrm{pot}}(t)$, and
define the error as the root-mean-square deviation, in decades, between the envelopes of the
potential energy,

\begin{equation}
    \epsilon_{\mathrm{env}} = \sqrt{\frac{1}{\mathcal{T}}\int_0^\mathcal{T} \left( \log_{10}
        \frac{\mathcal{M}\bigl[\hat{E}_{\mathrm{pot}}\bigr](t)}{\mathcal{M}\bigl[\hat{E}^{\mathrm{lin}}_{\mathrm{pot}}\bigr](t)}
    \right)^2 dt} ,
    \label{eq:env-error}
\end{equation}
with $\mathcal{M}[\cdot]$ the running maximum over one oscillation period $\pi/\omega_r$; in
practice, half a period is excluded at both ends of the interval, where the running maximum is
truncated. This error grows both with a wrong damping rate and with a noise floor, at which the
potential energy stops decaying, while by construction it is insensitive to the phase of the
oscillation.

Fig.~\ref{fig:landau-perf}(a) shows the potential energy obtained with PIC for an increasing number
of particles and with VP-LBM using D2Q49. The PIC curves level off at a noise floor that is
inversely proportional to $N_p$, and hence, at large $N_p$, to the cost, whereas VP-LBM follows the
Landau decay over the full simulated interval.

Fig.~\ref{fig:landau-perf}(b) reports the error as a function of the time to solution. For PIC, the
error decreases from about 2.7 decades at $N_p = 10^5$ to about 0.7 decades at $N_p = 2\times10^8$,
and is essentially independent of the time step, which therefore affects only the cost; other grids
change the error by at most 22\%, and leave the comparison unchanged. For VP-LBM, the error does not
depend on the resolution, consistently with the transfer of the rescaled rates discussed in
Sec.~\ref{sec:landau-regularization}, so that the coarsest grid delivers the same accuracy at the
lowest cost. The error is instead set by the stencil. D2Q9, whose dynamics are purely fluid, stays at
about 1.4 decades; D2Q25 reaches 0.4 decades and D2Q49 about 0.09 decades, while D2Q141
saturates at 0.2--0.3 decades, in line with the saturation of the MRT error beyond D2Q49 in
Fig.~\ref{fig:landau-damping-recurence}(e). As a result, already the coarsest D2Q49 simulation
attains an error about eight times smaller than that of the most expensive PIC configuration, with
$2\times10^8$ particles, at a time to solution between about 260 and 1000 times shorter, depending
on the PIC time step.

This comparison is subject to two caveats. First, the PIC noise floor can be lowered by
noise-reduction techniques, such as quiet starts~\cite{PIC1, quiet_start} or $\delta f$ formulations~\cite{delta-f-pic}, which are not employed
here. Second, the cost of generating the PIC training data is not included and must be amortized
over the subsequent use of the learned rates.

In summary, at equal time to solution, the error of VP-LBM with learned MRT collisions and the D2Q49
stencil is between about thirteen and thirty times smaller than that of PIC, and VP-LBM follows the
Landau damping of the wave well below the PIC noise floor.

\section{Conclusion}\label{sec:conclusion}
In this work, we have shown that the lattice Boltzmann method can serve as a reduced kinetic solver
for the Vlasov-Poisson system, provided its collision operator is learned from data. Kinetic effects
such as Landau damping govern the dynamics of collisionless plasmas, but capturing them currently
requires either fully kinetic simulations, which are expensive or noisy, or fluid closures, which
are ad hoc. LBM represents velocity space by a small set of discrete velocities, which makes it
cheap and noise-free; collisionless dynamics, however, continuously generate phase-space structures
finer than this set can resolve, and the solution is eventually corrupted by numerical recurrence.
Rather than resolving these structures, we have embedded their effect in the relaxation rates of a
multiple-relaxation-time collision operator, learned from particle-in-cell reference data by
backpropagating through a fully differentiable solver.

Without this embedding, VP-LBM recovers the fluid (Bohm-Gross) limit and, for large enough stencils,
Landau damping over finite times. With it, VP-LBM reproduces both the kinetic damping rate and the
oscillation frequency over the entire simulated interval, from relatively compact stencils such as
D2Q25 onwards and across the full range of wavenumbers considered. At equal time to solution, its
error is more than an order of magnitude smaller than that of PIC, and it follows the damped
dynamics well below the PIC noise floor.

The key observation behind these results is that, in the absence of physical collisions, the
collision operator of LBM is free of its conventional role, and can be used to embed the
velocity-space dynamics that the discrete velocity set cannot resolve. Since the operator is local
and acts only on the non-equilibrium part of the distribution function, the embedding preserves the
locality and the noise-free character that make LBM attractive in the first place. Its structure
matters, however. A single BGK rate, however tuned, proves insufficient, whereas independent rates
for each moment degree recover the kinetic response while remaining small, so that the operator acts
as a weak regularization rather than as physical collisions. Rates optimized for a single regime
establish what the embedding can achieve, while rates predicted by a neural network carry over to
unseen wavenumbers and, suitably rescaled, to other numerical resolutions without retraining.

The underlying idea, learning the relaxation rates of a collision operator to represent dynamics
that the discretization cannot resolve, is not limited to collisionless plasmas. It could equally be
applied to rarefied gas flows, where compact velocity sets fail to capture the non-equilibrium
effects that arise at large Knudsen numbers, or to subgrid-scale modelling of under-resolved
turbulence, where the relaxation rates already serve as an effective eddy viscosity, extending
earlier work on learned LBM collision operators~\cite{learn-collision-operator, subgrid-modelling,
learning-collision-operator-invariant}.

This work can be regarded as a first step towards the use of learned collision operators in kinetic
plasma simulations, and paves the way to two natural extensions: i) training over a broader class
of initial conditions and regimes, with rates that depend on additional parameters, such as the
perturbation amplitude, beyond the linear Landau damping of a small velocity perturbation considered
here; ii) the extension to bounded domains with plasma-wall interactions, which are central to many
target applications and require kinetic boundary conditions for the lattice populations.

With both steps in place, the proposed electron model can be incorporated within a hybrid PIC
framework, in which the ions are advanced kinetically while the electron dynamics are evolved on the
lattice. More broadly, learned collision operators of this kind might become a practical building
block for multiscale kinetic simulations, wherever kinetic accuracy is required but full kinetic
resolution is out of reach.

\begin{acknowledgments}
This publication is part of the project ``Accelerating Rarefied Gas Dynamics'' with file number
KICH1.ST04.22.017 of the research program ``Emerging Key Enabling Technologies'' which is (partly)
financed by the Dutch Research Council (NWO) under the grant
\url{https://doi.org/10.61686/FCAKD50017}. This work used the Dutch national e-infrastructure with
the support of the SURF Cooperative. 
We also acknowledge access to the COKA computing cluster at Università di Ferrara.
\end{acknowledgments}

\begin{dataavailability}
The code and data that support the findings of this publication are openly available through \url{https://github.com/Youri-Martin/VP-LBM}
\end{dataavailability}

% \clearpage
\appendix
% \onecolumngrid
% \raggedbottom
\section{Particle-in-cell method}\label{app:pic}
The particle-in-cell (PIC) method~\cite{PIC1, PIC2} represents the plasma through a finite set of
Lagrangian computational particles, which move through phase space under the action of the
electrostatic field, while the field itself is computed on an Eulerian grid. Each computational
particle carries a weight $W_i$ and represents a cluster of many physical particles, so that a
coarse-grained representation of the distribution function $f_s$ is given by the superposition

\begin{equation}
    f_s(\vec{x}, \vec{v}, t) = \sum_i W_i S_x(\vec{x}-\vec{x}_i) S_v(\vec{v}-\vec{v}_i),
\end{equation}
with $\vec{x}_i$ and $\vec{v}_i$ the position and velocity of the $i$-th computational particle, and
$S_x$ and $S_v$ the shape functions in configuration and velocity space, respectively. The standard
choice~\cite{PIC1, PIC2} for the shape functions is
\begin{align}
    S_x(\vec{x}-\vec{x}_i) &= \prod_{j=1}^{d} \frac{1}{\Delta_p} b_l\!\left(\frac{x_j - x_{i,j}}{\Delta_p}\right), \label{eq:shape-function} \\
    S_v(\vec{v}-\vec{v}_i) &= \delta(\vec{v}-\vec{v}_i),
\end{align}
with $b_l$ the B-spline of order $l$, $\Delta_p$ the particle width, and $d$ the number of spatial
dimensions. Plugging this representation into the Vlasov equation and taking its zeroth- and
first-order moments~\cite{PIC1, PIC2} yields the evolution equations of the particles,
\begin{align}
    \frac{dW_i}{dt} &= 0, \\
    \frac{d\vec{x}_i}{dt} &= \vec{v}_i, \\
    \frac{d\vec{v}_i}{dt} &= \frac{q_i}{m_i}\vec{E}_i,
\end{align}
with
\begin{equation}
    \vec{E}_i = -\int S_x(\vec{x}-\vec{x}_i)\,\nabla V(\vec{x})\,d\vec{x}
\end{equation}
the electric field averaged over the shape of the particle. The weights of the computational
particles are thus conserved, and their dynamics are governed by Newton's equations of motion.

The electrostatic potential $V$ follows from the Poisson equation, with charge density
$\rho_c(\vec{x}) = \sum_i q_i W_i\, S_x(\vec{x}-\vec{x}_i)$, which is solved on an Eulerian grid
with spacing $\Delta x = \Delta_p$. Averaged over a grid cell, the shape function reduces to the
B-spline $b_{l+1}$~\cite{PIC1, PIC2}, which is therefore used to assign the charges of the particles
to the grid. The conventional choice is the cloud-in-cell shape function, i.e. $l=0$ along each
direction in Eq.~\eqref{eq:shape-function}, which represents each particle as a uniform cloud, so
that the charge density on the grid follows from linear interpolation along each spatial dimension.
Higher-order shape functions ($l>0$) give smoother charge assignments and reduced noise, at an
increased computational cost.

The Poisson equation can be solved with any suitable method (e.g. iterative finite differences or
spectral methods), and the resulting electric field is interpolated back to the particles with the
same spline, yielding $\vec{E}_i$. PIC therefore provides a mean-field approximation of the
interaction, without evaluating all particle-particle interactions directly, which makes large-scale
simulations feasible. Since the field is computed on the grid, however, only its variations on
scales longer than the grid spacing can be represented accurately~\cite{PIC1}.

The particles can be advanced in time with standard integrators, such as the leapfrog scheme, in
which positions and velocities are staggered by half a time step,

\begin{align}
    \vec{a}_i(t) &= \frac{q_i}{m_i}\,\vec{E}_i(t), \\
    \vec{v}_{i}\bigl(t+\tfrac{\Delta t}{2}\bigr) &= \vec{v}_{i}\bigl(t-\tfrac{\Delta t}{2}\bigr) + \vec{a}_i(t)\,\Delta t, \\
    \vec{x}_{i}(t+\Delta t) &= \vec{x}_{i}(t) + \vec{v}_{i}\bigl(t+\tfrac{\Delta t}{2}\bigr)\,\Delta t.
\end{align}

To avoid numerical artifacts, the time step and the grid spacing must resolve the plasma frequency
and the Debye length, respectively~\cite{stability_PIC},

\begin{align}
    \omega_p \Delta t &\lesssim 0.2, \\
     \frac{\lambda_D}{\Delta x} &\gtrsim 2.
\end{align}

The PIC simulations in this work employ the cloud-in-cell shape function and the leapfrog scheme
described above, together with the same spectral Poisson solver as VP-LBM (Sec.~\ref{sec:method}).

\section{Lattice Boltzmann method}\label{app:lbm}
The lattice Boltzmann method~\cite{LBM_BOOK_1, LBM_BOOK_2} is based on a discretized version of the
Boltzmann equation,

\begin{equation}
\partial_t f + \vec{v}\cdot\nabla_{\vec{x}} f + \vec{a} \cdot\nabla_{\vec{v}} f = \Omega(f), \label{eq:boltzmann}
\end{equation}
with $\Omega(f)$ the collision operator and $\vec{a}$ the acceleration due to an external or
self-consistent force field. The distribution function $f(\vec{x}, \vec{v}, t)$ is discretized in
velocity space by a small set of populations $f_i(\vec{x}, t)$, each associated with a discrete
velocity $\vec{c}_i \in \mathbb{Z}^d$ and a weight $w_i$, e.g. $\vec{c}_i = (c_{i,x}, c_{i,y})^\top$
in 2D. The discrete velocities are the abscissae of a Gauss-Hermite-type quadrature, which
integrates exactly the moments of the Maxwellian up to a given degree~\cite{higher_order}.

The set of discrete velocities and weights is referred to as the stencil, and is denoted by
D$d$Q$q$, with $d$ the number of spatial dimensions and $q$ the number of discrete velocities. Each
stencil comes with a fixed lattice speed of sound $c_s$, Eq.~\eqref{eq:speed_of_sound}. The stencils
employed in this work are listed in Tab.~\ref{tab:lbm_parameters}, together with the degree up to
which each of them integrates the Maxwellian moments exactly; we remark that this degree does not
grow monotonically with $q$. In fluid dynamics, higher-order stencils are employed to recover
higher-order hydrodynamic moments~\cite{higher_order}, e.g. in simulations of thermal compressible
flows~\cite{D2Q37_Philippi, D2Q37_example_2} or of rarefied gases~\cite{rarefied_lbm}. The D2Q49,
D2Q81 and D2Q141 stencils are rarely used, and their weights are taken from Mattila et
al.~\cite{higher-stencils}. The 1D stencils of Tab.~\ref{tab:lbm_parameters_1d} are obtained by
collapsing the corresponding 2D stencils, i.e. by summing, for each distinct value of $c_{i,x}$, the
weights of all velocities that share it.

Space is discretized on a uniform Eulerian grid with spacing $\Delta x = \Delta t$ in lattice units,
so that each integer velocity $\vec{c}_i$ maps a lattice node exactly onto another node within one
time step. This leads to the lattice Boltzmann equation,

\begin{equation}
    f_i(\vec{x} + \vec{c}_i \Delta t, t+\Delta t) = f_i(\vec{x}, t) + \Omega_i(\vec{x}, t) + F_i,
    \label{eq:lbe}
\end{equation}
with $\Omega_i$ the discrete collision operator and $F_i$ the forcing term, Eq.~\eqref{eq:edm}.
Eq.~\eqref{eq:lbe} is solved with the \emph{stream}-and-\emph{collide} paradigm,

\begin{align}
    f_i^{\star}(\vec{x}, t) &= f_i(\vec{x}, t) +\Omega_i(\vec{x}, t) + F_i, \\
    f_i(\vec{x}, t + \Delta t) &= f_i^{\star} (\vec{x} + \vec{c}_i \Delta t, t),
\end{align}
in which collisions are local but non-linear, while streaming is non-local but linear. The
conventional choice for the collision operator is the single-relaxation-time BGK model~\cite{BGK},

\begin{equation}
    \Omega_i (\vec{x}, t) = -\frac{\Delta t}{\tau}\left[f_i(\vec{x}, t) - f_i^{\rm eq}(\vec{x}, t)\right],
\end{equation}
with $\tau$ the relaxation time, related to the kinematic viscosity by $\nu = c_s^2(\tau - \Delta
t/2)$, and $f_i^{\rm eq}$ the equilibrium distribution. The latter is obtained from the
Gauss-Hermite expansion of the Maxwell-Boltzmann distribution, truncated at second order,

\begin{equation}
    f_i^{\rm eq}(\rho, \vec{u}) = w_i \rho \left[1 + \frac{\vec{c}_i \cdot \vec{u}}{c_s^2} + \frac{(\vec{c}_i\cdot \vec{u})^2}{2 c_s^4} - \frac{\vec{u}\cdot\vec{u}}{2c_s^2}\right],
    \label{eq:lbm-equilibrium}
\end{equation}
where the density $\rho$ and the velocity $\vec{u}$ are the zeroth- and first-order moments of the
distribution function, which in LBM read

\begin{align}
    \rho &= \sum_i f_i, \\
    \rho\vec{u} &= \sum_i \vec{c}_i f_i.
\end{align}

\section{MRT matrix construction}\label{app:mrt-d2q9}

Some of the stencils employed in this work are unconventional, and the construction of the moment
transformation matrix $M$ therefore requires some care. We build $M$ by greedily selecting basis
polynomials in order of increasing total degree $n$, i.e. by retaining each candidate polynomial if,
evaluated on the stencil, it is linearly independent of those already selected. Following the
symmetry arguments of Rubinstein and Luo~\cite{MRT_basis}, the candidate polynomials take the form

\begin{equation}
    p^{\chi}_{n, l, k} = r^{2k}\,\phi^{\chi}_l(c_x, c_y), \qquad \chi \in \{\mathrm{Re}, \mathrm{Im}\},
    \label{eq:basis-functions}
\end{equation}
with $n = l + 2k$, which separates into a radial part and an angular part,

\begin{align}
    r^{2k} &= (c_x^2 + c_y^2)^k, \\
    \phi^{\mathrm{Re}}_l &= \mathrm{Re} (c_x + ic_y)^l, \qquad \phi^{\mathrm{Im}}_l = \mathrm{Im} (c_x + ic_y)^l,
\end{align}
with $\phi^{\chi}_l$ a harmonic polynomial of degree $l$. The superscript $\chi$ labels the real and
imaginary branches, which are distinct polynomials sharing the same index triple $(n,l,k)$; for $l =
0$, the imaginary branch vanishes identically, and only $\chi = \mathrm{Re}$ is retained. The
selected polynomials are then orthogonalized by a QR decomposition (equivalent to Gram-Schmidt) with
respect to a discrete inner product induced by the stencil. We consider two choices, the unweighted and the weighted inner product, 

\begin{align}
  \langle f,g\rangle   &= \sum_i f(\vec{c}_i)\,g(\vec{c}_i),       \label{eq:inner_unweighted}\\
  \langle f,g\rangle_w &= \sum_i w_i\, f(\vec{c}_i)\,g(\vec{c}_i), \label{eq:inner_weighted}
\end{align}
with the sum running over the discrete velocities $\vec{c}_i$. The resulting basis is orthogonal and orthonormal in the weighted case, respectively, 

\begin{align}
  M M^\top                   &= \mathrm{diag}(\dots), \label{eq:orth_unweighted}\\
  M\,\mathrm{diag}(\bm{w})\,M^\top &= I,                    \label{eq:orth_weighted}
\end{align}
which allows for a diagonal relaxation matrix $S$ in the MRT collision operator, Eq.~\eqref{eq:mrt}.
In principle, any orthogonal basis would serve this purpose; we follow the construction above since
it keeps the basis vectors physically meaningful, with the leading rows corresponding to density,
momentum, stress, and so on. Each moment inherits the degree $n$ of its generating polynomial, which
determines the relaxation rate $s_n$ it is assigned (Sec.~\ref{sec:collisional_reg}).

As an example, for the D2Q9 stencil the greedy selection yields the polynomials

\begin{align*}
  p^{\mathrm{Re}}_{0,0,0} &= 1,                            &
  p^{\mathrm{Re}}_{2,2,0} &= c_x^2 - c_y^2,                \\
  p^{\mathrm{Re}}_{1,1,0} &= c_x,                          &
  p^{\mathrm{Re}}_{3,1,1} &= c_x\bigl(c_x^2 + c_y^2\bigr), \\
  p^{\mathrm{Im}}_{1,1,0} &= c_y,                          &
  p^{\mathrm{Im}}_{3,1,1} &= c_y\bigl(c_x^2 + c_y^2\bigr), \\
  p^{\mathrm{Re}}_{2,0,1} &= c_x^2 + c_y^2,                &
  p^{\mathrm{Re}}_{4,0,2} &= \bigl(c_x^2 + c_y^2\bigr)^2,  \\
  p^{\mathrm{Im}}_{2,2,0} &= 2 c_x c_y,
\end{align*}

\medskip
and their orthogonalization under the unweighted inner product yields the basis, in which we write $r^2 = c_x^2 + c_y^2$ for
compactness,
\begin{align*}
  m_0 &= 1,                 &
  m_5 &= c_x^2 - c_y^2,                                 \\
  m_1 &= c_x,               &
  m_6 &= c_x\bigl(r^2 - \tfrac{5}{3}\bigr),             \\
  m_2 &= c_y,               &
  m_7 &= c_y\bigl(r^2 - \tfrac{5}{3}\bigr),             \\
  m_3 &= r^2 - \tfrac{4}{3}, &
  m_8 &= r^4 - \tfrac{7}{3} r^2 + \tfrac{8}{9},         \\
  m_4 &= 2 c_x c_y.
\end{align*}

The moments $m_3$--$m_5$ relax with the rate $s_2$, $m_6$ and $m_7$ with $s_3$, and $m_8$ with
$s_4$, so that $K = 3$ (Tab.~\ref{tab:lbm_parameters}). Evaluating the basis on the D2Q9 velocities,
ordered as
\begin{equation*}
    \begin{split}
    \{\vec{c}_i\} = \{&(0,0), (1,0), (-1,0), (0,1), (0,-1), \\
    &(1,1), (-1,1), (1,-1), (-1,-1)\},
    \end{split}
\end{equation*}
yields the transformation matrix
\[
  \setlength{\arraycolsep}{1pt}
  \renewcommand{\arraystretch}{1.4}
  M =
  \begin{pmatrix}
     1            &  1            &  1            &  1            &  1            &  1           &  1           &  1           &  1           \\
     0            &  1            & -1            &  0            &  0            &  1           & -1           &  1           & -1           \\
     0            &  0            &  0            &  1            & -1            &  1           &  1           & -1           & -1           \\
    -\tfrac{4}{3} & -\tfrac{1}{3} & -\tfrac{1}{3} & -\tfrac{1}{3} & -\tfrac{1}{3} &  \tfrac{2}{3} &  \tfrac{2}{3} &  \tfrac{2}{3} &  \tfrac{2}{3} \\
     0            &  0            &  0            &  0            &  0            &  2           & -2           & -2           &  2           \\
     0            &  1            &  1            & -1            & -1            &  0           &  0           &  0           &  0           \\
     0            & -\tfrac{2}{3} &  \tfrac{2}{3} &  0            &  0            &  \tfrac{1}{3} & -\tfrac{1}{3} &  \tfrac{1}{3} & -\tfrac{1}{3} \\
     0            &  0            &  0            & -\tfrac{2}{3} &  \tfrac{2}{3} &  \tfrac{1}{3} &  \tfrac{1}{3} & -\tfrac{1}{3} & -\tfrac{1}{3} \\
     \tfrac{8}{9} & -\tfrac{4}{9} & -\tfrac{4}{9} & -\tfrac{4}{9} & -\tfrac{4}{9} &  \tfrac{2}{9} &  \tfrac{2}{9} &  \tfrac{2}{9} &  \tfrac{2}{9}
  \end{pmatrix}.
\]

This is the classical Gram-Schmidt MRT moment matrix~\cite{LBM_BOOK_2}, up to a reordering and a
rescaling of the moments. The same construction applies without modification to the larger stencils.

\section{Additional results}\label{app:add-res}

This appendix collects the supporting results referred to in the main text, namely the
one-dimensional counterpart of the Landau damping study of Secs.~\ref{sec:landau-damping}
and~\ref{sec:landau-regularization}, the comparison with the Lenard-Bernstein and hypercollisional
operators, the relaxation rates predicted by the neural network, and the dispersion curves of the
stencils omitted from Fig.~\ref{fig:landau-disp}.

\subsection{One-dimensional Landau damping}
\begin{figure*}[tbp]
    \centering
    \includegraphics[width=\textwidth]{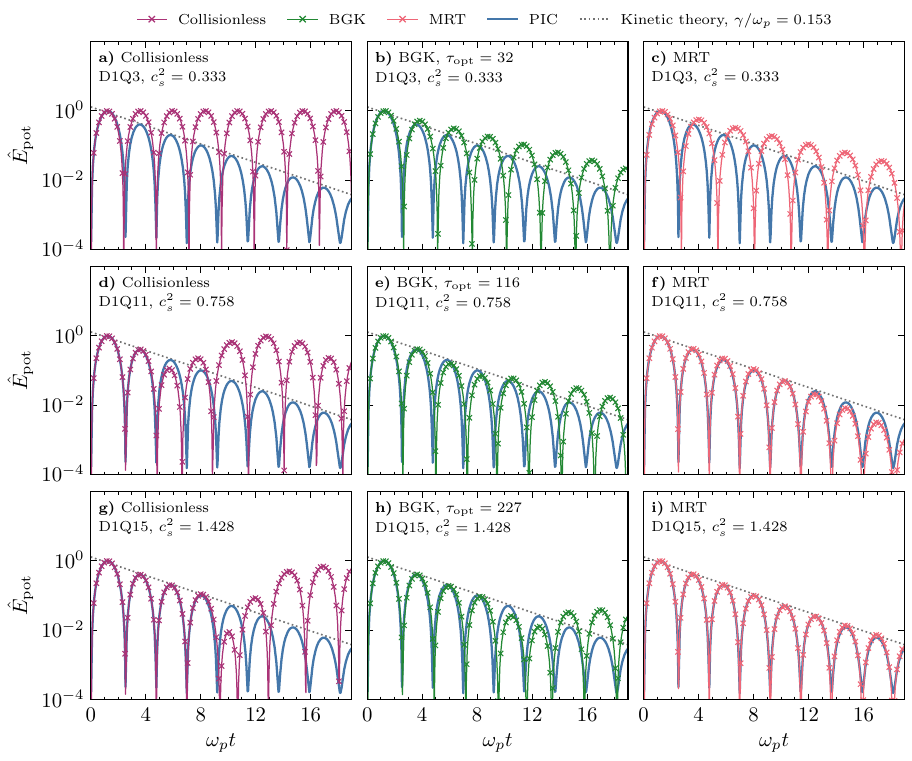}
    \caption{Landau damping simulated with VP-LBM in 1D for $k\lambda_D = 0.5$ for D1Q3 (collapsed D2Q9), 
    D1Q11 (collapsed D2Q49), and D1Q15 (collapsed D2Q141). First column: collisionless VP-LBM. 
    Second column: VP-LBM with BGK collisions at the optimal relaxation time $\tau_{\text{opt}}$, obtained from a parameter scan. 
    Third column: VP-LBM with learned MRT collisions, with relaxation rates obtained by direct optimization.}
    \label{fig:app-1d}
\end{figure*}

The results presented in Secs.~\ref{sec:landau-damping} and~\ref{sec:landau-regularization} are
obtained in a 2D setup, although Landau damping is an intrinsically 1D phenomenon, which acts along
the wavevector. To verify that the observed behaviour is not an artifact of the 2D stencils, we
simulate the same physical setup with the collapsed 1D stencils of Tab.~\ref{tab:lbm_parameters_1d}.
The results, shown in Fig.~\ref{fig:app-1d}, reproduce the behaviour observed in 2D. For the larger
stencils, the collisionless scheme initially damps the wave at the correct rate, but exhibits
numerical recurrence, while D1Q3, i.e. the collapsed D2Q9, shows no damping at all (see
Sec.~\ref{sec:Fluid}). BGK collisions suppress the recurrence, at the cost of an incorrect damping
rate at late times, and only MRT collisions with learned rates recover the correct damping over the
full simulated interval, with an agreement that improves with the number of discrete velocities, as
in 2D.

We remark that the 1D simulations are equivalent to the 2D ones at $\theta = 0\degree$, for which
the projected velocities $\vec{c}_i\cdot\hat{\vec{k}}$ reduce to those of the collapsed stencil.
They therefore represent the least favourable orientation in terms of velocity resolution along
$\vec{k}$ (see Sec.~\ref{sec:landau-damping}), and show that the MRT approach does not rely on the
additional projected velocities available at oblique angles.

\subsection{Lenard-Bernstein and hypercollisions}
To assess whether the learned MRT rates can be replaced by simpler collision models, we compare them
with the two operators commonly employed in Hermite-based Vlasov solvers, introduced in
Sec.~\ref{sec:collisional_reg}. To this end, we repeat the Landau damping test of
Sec.~\ref{sec:landau-regularization} with the D2Q49 stencil, and set the relaxation time of each
moment degree $n$ as

\begin{equation}
  \tau_n = \left(\frac{n_{\text{max}}}{n}\right)^{p}\left(\tau_{n=n_{\text{max}}} - \frac{1}{2}\right)
           + \frac{1}{2},
\end{equation}
which recovers BGK for $p=0$, Lenard-Bernstein for $p=1$ and hypercollisions for $p>1$. For D2Q49,
$n_{\text{max}} = 10$, so that $n = 2,\dots,10$. For each $p \in \{0, 1, 2, 4, 6\}$, we scan the
overall collisionality $\tau_{n=n_{\text{max}}}$, analogously to the BGK scan of
Fig.~\ref{fig:landau-damping-recurence}(d), and evaluate the root-mean-square relative deviation
$\delta(\omega_p \mathcal{T}=19.0)$.

Two details are worth noting. First, all collision models, including the learned MRT operator, relax the moments of the same weighted basis of Appendix~\ref{app:mrt-d2q9}, which is orthonormal under the lattice weights, i.e. under the same inner product as the Hermite basis of Hermite-based solvers~\cite{fourier-hermite-recurence, artificial_collisions}. The models therefore differ only in the relaxation time assigned to each moment degree, and the comparison isolates the shape of the profile $\tau_n$. Second, we relax the degree-two
moment for all $p$, whereas Hermite-based solvers usually leave it unrelaxed. In LBM, energy is not
a collision invariant of the standard isothermal scheme, and on the smallest stencils it cannot be
imposed at all. Relaxing $n=2$ also keeps every member of the family consistent with the BGK
baseline and with the learned MRT operator, both of which relax the degree-two moment.

\begin{figure*}[tbp]
    \centering
    \includegraphics[width=\textwidth]{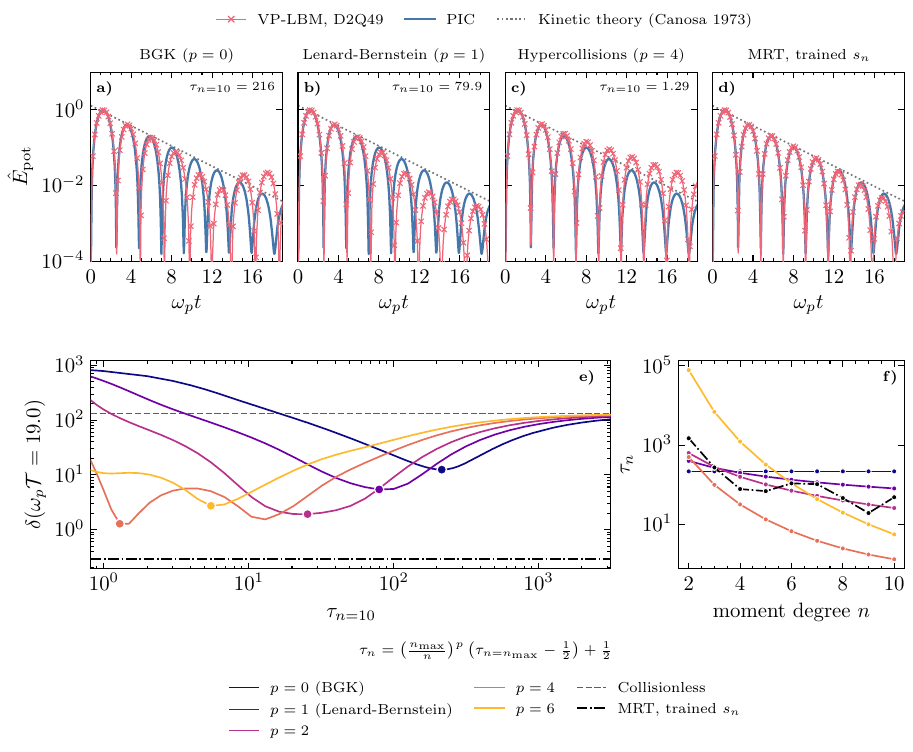}
    \caption{Landau damping simulated with VP-LBM on D2Q49 for different collision models. (a)--(c) Normalized electric potential energy for BGK ($p = 0$), Lenard-Bernstein ($p = 1$) and hypercollisions ($p = 4$), each at the optimal $\tau_{n=10}$ from~(e), and (d)~for MRT with learned rates, compared with PIC and the kinetic-theory damping rate computed by Canosa~\cite{dispersion_true}. (e)~Root-mean-square relative deviation $\delta(\omega_p \mathcal{T} = 19.0)$ versus $\tau_{n=10}$ for $p \in \{0,1,2,4,6\}$; dots mark the minimum of each curve. The dashed and dash-dotted lines show the collisionless and learned-MRT errors. (f)~Relaxation times $\tau_n$ at the optimum of each $p$, together with the learned MRT profile.}
    \label{fig:lenard-bernstein}
\end{figure*}

The results are shown in Fig.~\ref{fig:lenard-bernstein}. Panels (a)--(d) show the normalized
electric potential energy for each collision model at its best-performing parameters, which for
panels (a)--(c) are identified through the parameter scan of panel (e). Panel (f) shows the
relaxation times $\tau_n$ as a function of the moment degree $n$ at the optimal $\tau_{n=10}$,
together with the learned MRT profile. Increasing the power $p$ improves the results, but neither
BGK, nor Lenard-Bernstein, nor hypercollisions remove the recurrence completely. Even at the optimal
$\tau_{n=10}$, the late-time field energy in panels (a)--(c) departs both from PIC and from the
kinetic-theory damping rate. Only the learned MRT rates follow PIC over the full simulated interval,
with an error about four times lower than that of the best parametric profile. The learned profile spans almost two orders of magnitude, but is
non-monotonic in $n$, so that no power law in
$n$ can reproduce it. The improvement therefore comes from the freedom to set each relaxation time
independently, and not merely from adding dissipation at large $n$.

\subsection{Learned relaxation rates}
\begin{figure*}[tbp]
    \centering
    \includegraphics[width=\textwidth]{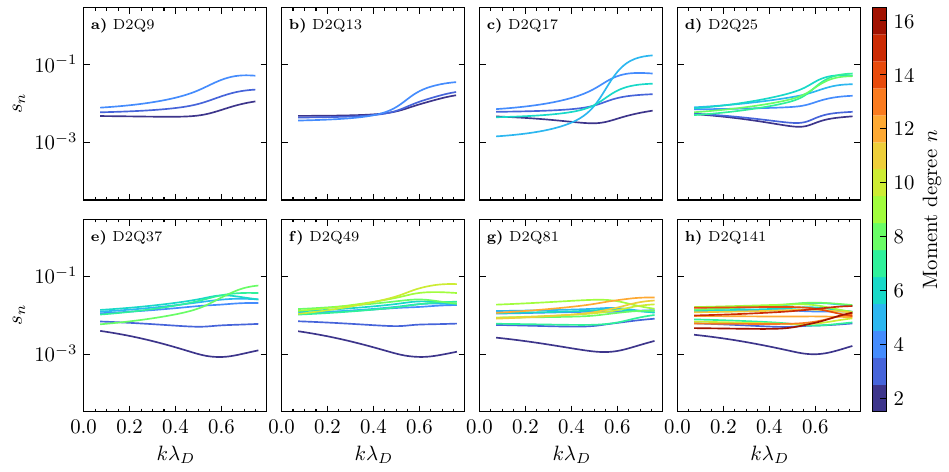}
    \caption{Neural-network-predicted relaxation rates $s_n$ as a function of the dimensionless wavenumber $k\lambda_D$, shown on a logarithmic scale for each of the eight velocity stencils considered. Colours distinguish the individual moment degree $n$, with the number of independent rates growing with the stencil size. Training data covered only $k\lambda_D>0.5$, so the predictions at smaller wavenumbers represent extrapolation beyond the training range.}
    \label{fig:relaxation-rates}
\end{figure*}

The relaxation rates used for the dispersion curves of Sec.~\ref{sec:landau-regularization} are
predicted by the neural network of Sec.~\ref{sec:diff-lbm}, which maps $k\lambda_D$ to the full rate
vector $\bm{s}$, and are shown in Fig.~\ref{fig:relaxation-rates} for all stencils. The rates are
smooth functions of $k\lambda_D$, although the network is trained on independent reference
trajectories at each wavenumber. All rates remain small, $s_n \lesssim 0.2$, so that the MRT
operator acts as a weak regularization. The rates of different moment degrees differ by up to two
orders of magnitude, with the degree-two rate typically being the smallest.

\subsection{Dispersion relation for the remaining stencils}
\begin{figure*}[tbp]
    \centering
    \includegraphics[width=\textwidth]{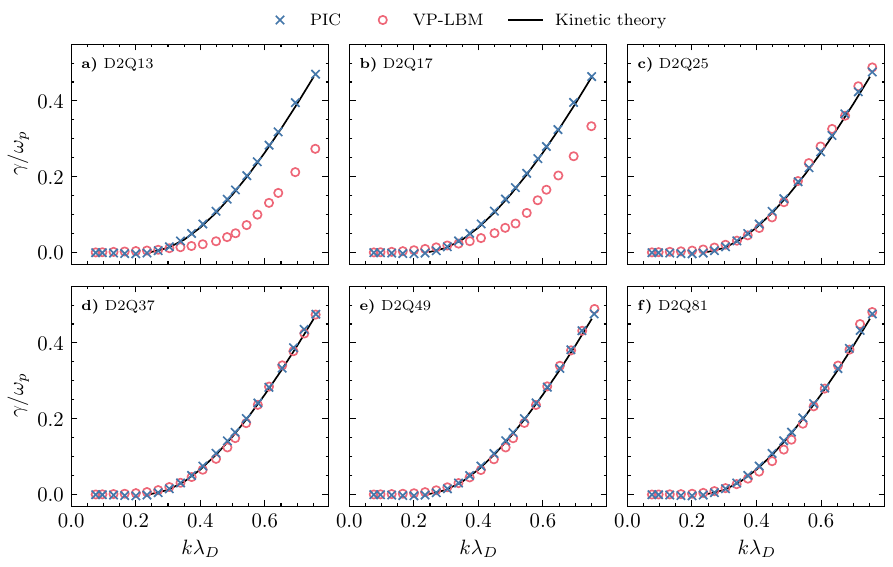}
    \caption{Landau damping rate $\gamma$ as a function of the dimensionless wavenumber $k\lambda_D$ for D2Q13 (a) to D2Q81 (f). Red circles: VP-LBM results; blue crosses: reference PIC results; black solid line: solution of the kinetic dispersion relation, Eq.~\eqref{eq:dispersion}, computed numerically by Canosa~\cite{dispersion_true}. A minimum stencil size of D2Q25 is required to obtain the correct damping rate for all $k\lambda_D$. Smaller stencils systematically underdamp the Langmuir wave.}
    \label{fig:app-damping}
\end{figure*}

\begin{figure*}[tbp]
    \centering
    \includegraphics[width=\textwidth]{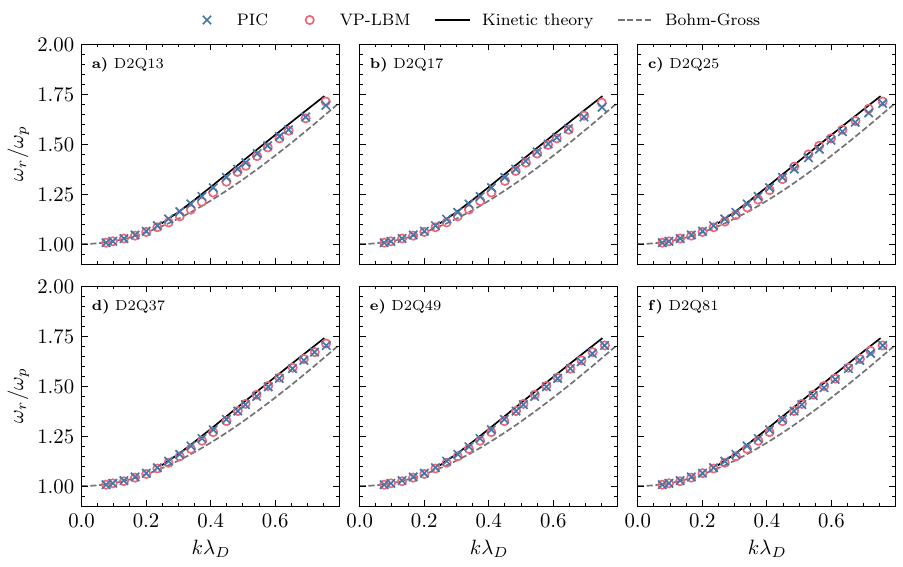}
    \caption{Measured frequency $\omega_r$ as a function of the dimensionless wavenumber $k\lambda_D$ for D2Q13 (a) to D2Q81 (f). Red circles: VP-LBM results; blue crosses: reference PIC results; black solid line: solution of the kinetic dispersion relation, Eq.~\eqref{eq:dispersion}, computed numerically by Canosa~\cite{dispersion_true}; dashed grey line: Bohm-Gross relation, corresponding to the fluid regime. For all stencils, the frequency agrees with the PIC reference.}
    \label{fig:app-freq}
\end{figure*}

Fig.~\ref{fig:landau-disp} reports the measured frequency and damping rate for the smallest and the
largest stencils, D2Q9 and D2Q141. For completeness, the corresponding curves of the intermediate
stencils, D2Q13 to D2Q81, are shown in Figs.~\ref{fig:app-damping} and~\ref{fig:app-freq}. While the
frequency is captured accurately by all stencils, the damping rate converges gradually with the
stencil size. D2Q13 and D2Q17 systematically underdamp the wave at large $k\lambda_D$, and at least
D2Q25 is required to recover the kinetic damping rate over the whole range of wavenumbers,
consistently with the error scaling of Fig.~\ref{fig:landau-disp}(c).

\begin{table*}[tbp]
\caption{Squared lattice speed of sound $c_s^2$, quadrature degree $N$ (highest polynomial degree for which all moments of the Maxwellian are integrated exactly), number of independent MRT relaxation rates $K$, and quadrature weights $w(c_x,c_y)$ of the D2Q9--D2Q141 velocity stencils. Weights are grouped by velocity shell, labelled by a representative velocity $(c_x,c_y)$; a blank entry indicates that the shell is absent from the corresponding stencil.}
\label{tab:lbm_parameters}
\par\vspace{4pt}
\centering
\footnotesize
\setlength{\tabcolsep}{4pt}
\renewcommand{\arraystretch}{1.25}
\begin{tabular}{l cccccccc}
\toprule
 & D2Q9 & D2Q13 \cite{stencil_13_25} & D2Q17 \cite{D2Q37_Philippi} & D2Q25 \cite{stencil_13_25} & D2Q37 \cite{D2Q37_Philippi} & D2Q49 \cite{higher-stencils} & D2Q81 \cite{higher-stencils} & D2Q141 \cite{higher-stencils} \\
\midrule
$c_s^2$    & $1/3$  & $2/5$  & $3.70252\cdot10^{-1}$ & $4/7$    & $6.97953\cdot10^{-1}$ & $7.57814\cdot10^{-1}$ & $1.06279\cdot10^{0}$ & $1.42768\cdot10^{0}$ \\
$N$        & 5 & 5 & 7 & 5 & 9 & 11 & 13 & 17 \\
$K$        & 3 & 3 & 5 & 7 & 7 & 9 & 11 & 15 \\
\midrule
$w(0,0)$ & $4/9$  & $2/5$  & $4.02005\cdot10^{-1}$ & $72/245$ & $2.33151\cdot10^{-1}$ & $2.14862\cdot10^{-1}$ & $1.53814\cdot10^{-1}$ & $1.15090\cdot10^{-1}$ \\
$w(1,0)$ & $1/9$  & $8/75$ & $1.16155\cdot10^{-1}$ & $16/147$ & $1.07306\cdot10^{-1}$ & $1.04663\cdot10^{-1}$ & $9.03846\cdot10^{-2}$ & $7.55953\cdot10^{-2}$ \\
$w(1,1)$ & $1/36$ & $1/25$ & $3.30064\cdot10^{-2}$ & $16/315$ & $5.76679\cdot10^{-2}$ & $5.92799\cdot10^{-2}$ & $6.09150\cdot10^{-2}$ & $5.77344\cdot10^{-2}$ \\
$w(2,0)$ &        & $1/300$ &               & $1/105$  & $1.42082\cdot10^{-2}$ & $1.63294\cdot10^{-2}$ & $2.42210\cdot10^{-2}$ & $2.90331\cdot10^{-2}$ \\
$w(2,1)$ &        &        &                & $8/2205$ & $5.35305\cdot10^{-3}$ & $6.65607\cdot10^{-3}$ & $1.31465\cdot10^{-2}$ & $1.80747\cdot10^{-2}$ \\
$w(2,2)$ &        &        & $7.90786\cdot10^{-5}$ & $1/8820$ & $1.01194\cdot10^{-3}$ & $1.42362\cdot10^{-3}$ & $3.96251\cdot10^{-3}$ & $7.44355\cdot10^{-3}$ \\
$w(3,0)$ &        &        & $2.58415\cdot10^{-4}$ &        & $2.45301\cdot10^{-4}$ & $3.86414\cdot10^{-4}$ & $1.85426\cdot10^{-3}$ & $4.25499\cdot10^{-3}$ \\
$w(3,1)$ &        &        &                &        & $2.83414\cdot10^{-4}$ & $4.42847\cdot10^{-4}$ & $1.60351\cdot10^{-3}$ & $3.77591\cdot10^{-3}$ \\
$w(3,2)$ &        &        &                &        &                & & $2.22491\cdot10^{-4}$ & $9.55107\cdot10^{-4}$ \\
$w(3,3)$ &        &        &                &        &                & $2.91690\cdot10^{-6}$ & $5.44948\cdot10^{-5}$ & $2.74274\cdot10^{-4}$ \\
$w(4,0)$ &        &        &                &        &                & & $1.00054\cdot10^{-4}$ & $4.99270\cdot10^{-4}$ \\
$w(4,1)$ &        &        &                &        &                & & $3.43983\cdot10^{-5}$ & $2.17669\cdot10^{-4}$ \\
$w(4,2)$ &        &        &                &        &                & & $1.88371\cdot10^{-5}$ & $1.38526\cdot10^{-4}$ \\
$w(4,3)$ &        &        &                &        &                & & & $5.93237\cdot10^{-6}$ \\
$w(4,4)$ &        &        &                &        &                & $2.20463\cdot10^{-7}$ & & $3.31019\cdot10^{-6}$ \\
$w(5,0)$ &        &        &                &        &                & $8.86851\cdot10^{-7}$ & $2.40445\cdot10^{-6}$ & $1.29051\cdot10^{-5}$ \\
$w(5,1)$ &        &        &                &        &                & & & $1.61612\cdot10^{-5}$ \\
$w(5,2)$ &        &        &                &        &                & & $4.35011\cdot10^{-7}$ & $2.41595\cdot10^{-6}$ \\
$w(5,3)$ &        &        &                &        &                & & & $1.30864\cdot10^{-6}$ \\
$w(6,0)$ &        &        &                &        &                & & & $1.11184\cdot10^{-7}$ \\
$w(6,1)$ &        &        &                &        &                & & & $4.61213\cdot10^{-7}$ \\
$w(6,3)$ &        &        &                &        &                & & & $3.65305\cdot10^{-8}$ \\
$w(7,0)$ &        &        &                &        &                & & & $8.32739\cdot10^{-9}$ \\
$w(7,2)$ &        &        &                &        &                & & & $2.31093\cdot10^{-9}$ \\
\bottomrule
\end{tabular}
\end{table*}

\begin{table*}[tbp]
\caption{Squared lattice speed of sound $c_s^2$ and quadrature weights $w(c_x)$ of the D1Q3--D1Q15 velocity stencils, 
obtained by collapsing the 2D stencils. Weights are grouped by velocity shell, labelled by a representative velocity $c_x$; 
a blank entry indicates that the shell is absent from the corresponding stencil.}
\label{tab:lbm_parameters_1d}
\par\vspace{4pt}
\centering
\footnotesize
\setlength{\tabcolsep}{4pt}
\renewcommand{\arraystretch}{1.25}
\begin{tabular}{l cccccccc}
\toprule
 & D1Q3 & D1Q5 & D1Q5 & D1Q7 & D1Q7 & D1Q11 & D1Q11 & D1Q15 \\
 & (D2Q9) & (D2Q13) & (D2Q25) & (D2Q17) & (D2Q37) & (D2Q49) & (D2Q81) & (D2Q141) \\
\midrule
$c_s^2$  & $1/3$ & $2/5$   & $4/7$    & $3.70252\cdot10^{-1}$ & $6.97953\cdot10^{-1}$ & $7.57814\cdot10^{-1}$ & $1.06279\cdot10^{0}$ & $1.42768\cdot10^{0}$ \\
\midrule
$w(0)$ & $2/3$ & $31/50$ & $26/49$  & $6.34832\cdot10^{-1}$ & $4.76670\cdot10^{-1}$ & $4.57622\cdot10^{-1}$ & $3.86938\cdot10^{-1}$ & $3.33881\cdot10^{-1}$ \\
$w(1)$ & $1/6$ & $14/75$ & $32/147$ & $1.82168\cdot10^{-1}$ & $2.33915\cdot10^{-1}$ & $2.37421\cdot10^{-1}$ & $2.41783\cdot10^{-1}$ & $2.35234\cdot10^{-1}$ \\
$w(2)$ &       & $1/300$ & $5/294$  & $1.58157\cdot10^{-4}$ & $2.69382\cdot10^{-2}$ & $3.24888\cdot10^{-2}$ & $5.89225\cdot10^{-2}$ & $8.22616\cdot10^{-2}$ \\
$w(3)$ &       &         &          & $2.58415\cdot10^{-4}$ & $8.12130\cdot10^{-4}$ & $1.27794\cdot10^{-3}$ & $5.61526\cdot10^{-3}$ & $1.42801\cdot10^{-2}$ \\
$w(4)$ &       &         &          &                &                & $4.40926\cdot10^{-7}$ & $2.06525\cdot10^{-4}$ & $1.23015\cdot10^{-3}$ \\
$w(5)$ &       &         &          &                &                & $8.86851\cdot10^{-7}$ & $3.27447\cdot10^{-6}$ & $5.26766\cdot10^{-5}$ \\
$w(6)$ &       &         &          &                &                &                & & $1.10667\cdot10^{-6}$ \\
$w(7)$ &       &         &          &                &                &                & & $1.29492\cdot10^{-8}$ \\
\bottomrule
\end{tabular}
\end{table*}

\clearpage
\bibliography{biblio}
\end{document}